\documentclass[reprint,aps,prl,footinbib,floatfix,twocolumn,longbibliography,superscriptaddress]{revtex4-2}
\usepackage{amssymb}
\usepackage{color}
\usepackage{amsmath}
\usepackage{amsbsy}
\usepackage{amsthm}
\usepackage{graphicx}
\usepackage{bbm}
\usepackage{bm}
\usepackage{epsfig}
\usepackage{xfrac}
\usepackage{xcolor}
\usepackage{enumerate}
\usepackage{multirow}
\usepackage{physics}
\usepackage[T2A,T1]{fontenc}
\usepackage{ tipa }
\usepackage[english]{babel}
\usepackage{symbols}
\usepackage{makecell}
\usepackage{appendix}
\usepackage{dsfont}
\usepackage{float}
\usepackage{pdfpages}
\usepackage{bbold}
\usepackage{placeins}
\usepackage{relsize}
\usepackage{xcolor}
\usepackage{scalerel}
\usepackage{tikz}
\usetikzlibrary{svg.path}
\usepackage[normalem]{ulem}
\definecolor{orcidlogocol}{HTML}{A6CE39}
\tikzset{
  orcidlogo/.pic={
    \fill[orcidlogocol] svg{M256,128c0,70.7-57.3,128-128,128C57.3,256,0,198.7,0,128C0,57.3,57.3,0,128,0C198.7,0,256,57.3,256,128z};
    \fill[white] svg{M86.3,186.2H70.9V79.1h15.4v48.4V186.2z}
                 svg{M108.9,79.1h41.6c39.6,0,57,28.3,57,53.6c0,27.5-21.5,53.6-56.8,53.6h-41.8V79.1z M124.3,172.4h24.5c34.9,0,42.9-26.5,42.9-39.7c0-21.5-13.7-39.7-43.7-39.7h-23.7V172.4z}
                 svg{M88.7,56.8c0,5.5-4.5,10.1-10.1,10.1c-5.6,0-10.1-4.6-10.1-10.1c0-5.6,4.5-10.1,10.1-10.1C84.2,46.7,88.7,51.3,88.7,56.8z};
  }
}

\newcommand\orcid[1]{\href{https://orcid.org/#1}{$\,$\mbox{\scalerel*{
\begin{tikzpicture}[yscale=-1,transform shape]
\pic{orcidlogo};
\end{tikzpicture}
}{|}}}}

\usepackage{soul}

\definecolor{myurlcolor}{HTML}{A32520}
\definecolor{myrefcolor}{HTML}{A32520}

\usepackage[colorlinks]{hyperref}
\hypersetup{unicode=true,
    bookmarksopen=false,
    breaklinks=false,
    pdfborder={0 0 0},
	bookmarksnumbered=false,
	pdfstartview={FitH},
    citecolor=magenta,
	linkcolor=magenta,
	urlcolor=magenta}

\makeatletter
\AtBeginDocument{\let\LS@rot\@undefined}
\makeatother

\usepackage{needspace}
\AtBeginDocument{}

\hypersetup{citecolor=myurlcolor,linkcolor=myrefcolor,urlcolor=myurlcolor,
pdftitle={Universal Effects of Tidal Curvature on Radiative Decay of Multilevel Emitters}}

\makeatletter
\def\maketitle{
\@author@finish
\title@column\titleblock@produce
\suppressfloats[t]}
\makeatother

\begin{document}

\title{Universal Effects of Tidal Curvature on Radiative Decay of Multilevel Emitters}

\author{Navdeep Arya\orcid{0000-0003-0730-4835}}
\thanks{Contributed equally}
\email{navdeep.arya@fysik.su.se}
\affiliation{Department of Physics, \href{https://ror.org/05f0yaq80}{Stockholm University}, SE-106 91 Stockholm, Sweden}

\author{Kacper Dębski\orcid{0000-0002-8865-9066}}
\thanks{Contributed equally}
\email{kacper.debski@upol.cz}
\affiliation{Department of Optics, \href{https://ror.org/04qxnmv42}{Palacký University}, 17. listopadu 1192/12, 771 46 Olomouc, Czech Republic}

\author{Jerzy Paczos\orcid{0000-0002-0674-9819}}
\email{jerzy.paczos@fysik.su.se}
\affiliation{Department of Physics, \href{https://ror.org/05f0yaq80}{Stockholm University}, SE-106 91 Stockholm, Sweden}

\author{Radim~Filip\orcid{0000-0003-4114-6068}}
\email{filip@optics.upol.cz}
\affiliation{Department of Optics, \href{https://ror.org/04qxnmv42}{Palacký University}, 17. listopadu 1192/12, 771 46 Olomouc, Czech Republic}

\author{Magdalena Zych\orcid{0000-0002-8356-7613}}
\email{magdalena.zych@fysik.su.se}
\affiliation{Department of Physics, \href{https://ror.org/05f0yaq80}{Stockholm University}, SE-106 91 Stockholm, Sweden}

\author{Piotr T. Grochowski\orcid{0000-0002-9654-4824}}
\email{piotr@cft.edu.pl}
\affiliation{Department of Optics, \href{https://ror.org/04qxnmv42}{Palacký University}, 17. listopadu 1192/12, 771 46 Olomouc, Czech Republic}
\affiliation{Center for Quantum-Enabled Computing, \href{https://ror.org/04kfyt897}{Center for Theoretical Physics}, \href{https://ror.org/01dr6c206}{Polish Academy of Sciences}, Aleja Lotników 32/46, 02-668 Warsaw, Poland}

\begin{abstract}
How quickly an excited atom emits light depends on its electromagnetic surroundings as well as on its internal structure.
Spacetime curvature can alter an atom's energy levels and transition dipole moments through tidal deformation, as well as the electromagnetic field to which it couples.
Here we show that the latter effect alone can enhance or suppress spontaneous emission from a freely falling atom, depending on the orientation of the transition dipole.
Thus, the same spacetime curvature can enhance the decay rate of one transition while suppressing that of another within the same atom.
For a broad class of weakly curved spacetimes, this radiative correction takes a universal form, linear in the local tidal curvature.
Notably, the effect arises already within the electric-dipole approximation, and the fractional change in the decay rate depends on the transition wavelength rather than the atomic size.
The radiative correction competes with the effects of curvature on the internal structure of the emitter.
For a transition in a harmonically bound system, the two contributions cancel exactly at leading order.
For a multilevel atom with rotationally symmetric binding, a nonzero linear correction to the total decay rate requires an excited level with at least three magnetic substates.
Quantum coherence within this level can control the total curvature effect on the decay rate---changing only the relative phase between two of its magnetic substates can reverse its sign.
{However, even when the tidal effects on individual transition rates cancel in the total decay rate, the probabilities of decay to different lower states can change.
Information about curvature can thus still be encoded in the internal state of the atom after emission, without observing the emitted light.}
\end{abstract}

\maketitle

\textit{Introduction}---Spontaneous emission transfers energy from an excited atom to the electromagnetic field.
Its rate depends on the transition frequency and dipole moment, as well as on the electromagnetic modes to which the atom couples~\cite{Cohen-Tannoudji1989}.
Changing the electromagnetic surroundings can therefore speed up or slow down emission even at fixed transition frequency and dipole moment.
This is the basis for controlling spontaneous emission in cavities~\cite{Purcell1946,Goy1983}, near surfaces~\cite{Hulet1985,Tews1970}, and in photonic structures~\cite{Lodahl2004}.
Spatial anisotropy of the electromagnetic environment can make the emission rate depend on the orientation of the dipole moment~\cite{Dung2000,Scheel2008}.
Near a {dielectric} interface, for example, the orientation of the dipole can change both the rate and the angular distribution of the emitted light~\cite{Kreiter2002}.
{This orientation dependence means that transitions to different lower states of a multilevel atom can respond differently to the same electromagnetic environment~\cite{Agarwal2000,LeKien2005,Takahashi2017}.}
The surroundings can affect decay after a delay as well---light emitted by the atom can reflect from a distant mirror and change the decay rate when it returns~\cite{Dorner2002}.

Spacetime geometry can affect spontaneous emission through both the atom and the electromagnetic field, even in the absence of cavities or nearby surfaces.
Tidal effects arising from spacetime curvature can shift atomic energy levels~\cite{Parker1980,Parker1982,Leen1983} and modify the wavefunctions that determine transition dipole moments~\cite{Parker1980,Janson2025} [see Fig.~\ref{fig:one}(a)].
Curvature can also scatter emitted radiation back toward the atom, affecting its decay at later times~\cite{DeWitt1960,Poisson2011}.
Even in locally flat regions, global spacetime geometry can modify atomic transition rates, {as shown, for example, by the orientation dependence of electric-dipole decay outside a cosmic string~\cite{Iliadakis1995,Cai2015}.}
Atomic transition rates can also depend on the quantum state of the electromagnetic field, as for atoms held outside black holes~\cite{Zhou2012,Hu2013}.
These effects illustrate that gravitational modifications of atomic transition rates need not be determined by the local curvature alone.
The scope of the predictions is also limited by how the atom and its interaction with the field are modeled~\cite{Hu2012,Bukhari2024}.
{Despite their widespread use in curved-spacetime quantum optics, scalar monopole models~\cite{Louko2008,Yu2007,Zhu2008,Hodgkinson2014,Chen2022,Prokopec2023,Paczos2026} cannot capture the directional character of electric-dipole transitions, while two-level models, even with dipole coupling~\cite{Hu2013,Kashiwagi2026}, cannot account for the interplay between multiple atomic decay channels.}

Here we study spontaneous electric-dipole decay in freely falling multilevel atoms, accounting for the effects of local spacetime curvature on both the electromagnetic field and the internal atomic structure [see Fig.~\ref{fig:one}(a)].
We find that curvature-induced changes in the electromagnetic field give rise, at fixed transition frequency and dipole moment, to a universal correction to the spontaneous decay rate, which we call the radiative correction.
It is linear in curvature and depends on the gravitational background only through the local tidal curvature.
It arises without the electromagnetic field resolving the spatial extent of the atom and can be as large as the correction arising from tidal deformation~\cite{Parker1980,Parker1982}.
The radiative correction suppresses emission for a transition dipole moment oriented along a direction of tidal compression and enhances it along a direction of tidal stretching [Fig.~\ref{fig:one}(b)].
Radiative corrections to different transition rates within the same atom can therefore have opposite signs and cancel in the total decay rate.
For atoms with rotationally symmetric binding~\cite{Foot2004}, symmetry requires the total linear correction to vanish for isolated excited levels with total angular momentum \(J=0\) or \(J=1/2\).
For \(J=1\), changing only the relative phase between two magnetic substates {can change the sign of the curvature correction while leaving the flat-spacetime decay rate unchanged} [Fig.~\ref{fig:one}(c)].

\textit{Spontaneous emission in curved spacetime}---We first consider an individual electric-dipole transition of a freely falling atom.
We work in the local rest frame of the atom, defined by a nonrotating orthonormal tetrad carried by the atom, measuring frequencies and rates with respect to its proper time~\cite{Misner1973}.
{We denote by \(\hbar\omega>0\) the energy separation between the upper and lower atomic states \(\ket e\) and \(\ket g\) in flat spacetime.}
In the electric-dipole approximation, the interaction Hamiltonian is \(\hat H_I=-{\hat d^i}\hat E_i\)~\cite{Marzlin1995,Anandan2000,Schwartz2019}.
{Here \(\hat d^i\) and \(\hat E_i\) are the components of the flat-spacetime dipole operator and the electric-field operator along the spatial axes \(i=x,y,z\).}
{Repeated upper and lower indices are summed, with spatial indices raised and lowered using the Kronecker delta.}
{The transition dipole moment in flat spacetime has components \({d^i}=\bra g{\hat d^i}\ket e\), with complex conjugation denoted by an asterisk.}
We denote by \(\GammaDown\) the emission rate for \(\ket e\to\ket g\) and by \(\GammaUp\) the absorption rate for \(\ket g\to\ket e\).
Both rates are evaluated for the same initial field state.
In flat spacetime, their difference gives the Einstein \(A\) coefficient in the stationary limit, since stimulated emission and absorption occur at equal rates~\cite{Einstein1917,Cohen-Tannoudji1989,Clerk2010}.
{We use the same difference to define the
spontaneous contribution in curved spacetime,}
\begin{equation}
 A=\GammaDown-\GammaUp.
\end{equation}

\begin{figure}[!tp]
\centering
\includegraphics[width=\columnwidth]{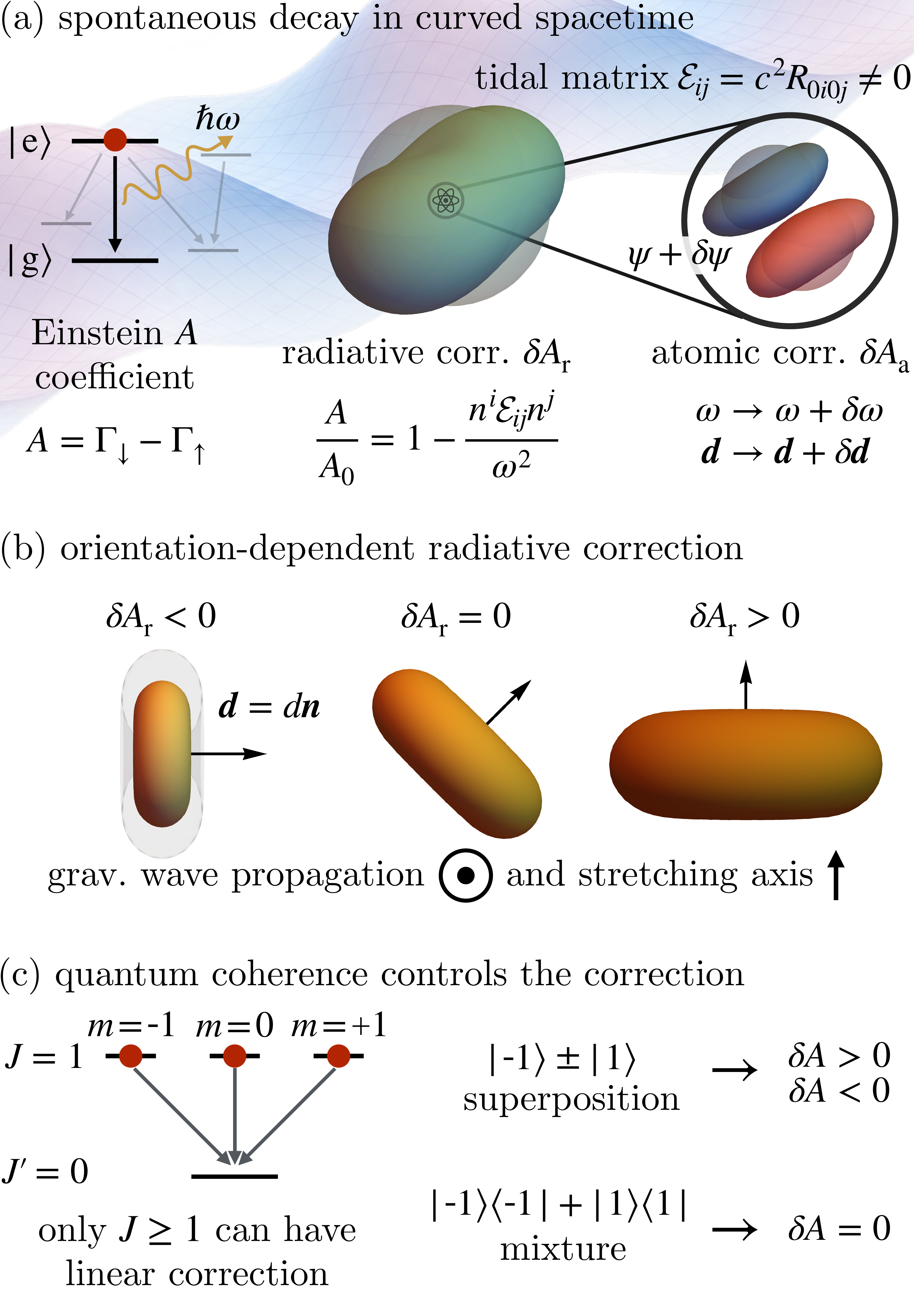}
\caption{\textit{Spontaneous electric-dipole decay in curved spacetime.}
We consider a freely falling atom in a weakly curved spacetime and determine the leading curvature correction to Einstein's \(A\) coefficient.
(a)~\textit{Radiative and atomic corrections.}
The total correction \(\delta A=\delta A_{\mathrm r}+\AtomicShift\) [Eq.~\eqref{eq:atomic}] combines the universal radiative contribution at fixed atomic transition frequency \(\omega\) and dipole moment \(\bm d\) with the atomic contribution arising from curvature-induced changes in these parameters.
{The green surface shows the normalized radiative response \(A/A_0\) [Eq.~\eqref{eq:result}] as a function of the orientation \(\bm n=\bm d/|\bm d|\) of a linearly polarized transition dipole, with the curvature correction exaggerated relative to the flat-spacetime response (sphere).
The atomic contribution is illustrated by the curvature-induced deformation \(\psi\to\psi+\delta\psi\) of a \(2p\) orbital.}
(b)~\textit{Orientation-dependent radiative correction.}
As an example, we consider a linearly polarized gravitational wave propagating along \(z\), out of the page, with instantaneous compression along \(x\) and stretching along \(y\).
The radiative correction suppresses decay for a transition dipole aligned with the compression axis, enhances it along the stretching axis, and vanishes at \(45^\circ\) to both.
The sizes of the dipole patterns schematically represent the corresponding integrated decay rates.
(c)~\textit{Quantum coherence controls the correction.}
For decay from \(J=1\) to \(J'=0\), the superpositions \((\ket{-1}\pm\ket{+1})/\sqrt{2}\) have orthogonal transition dipole moments and, in the spacetime considered in (b), opposite linear corrections \(\delta A\).
As a result, an incoherent mixture with the same substate populations has no linear correction.
A general selection rule requires \(J\geq1\) for a nonzero linear correction to the total decay rate of an atom with rotationally symmetric binding in flat spacetime.
}
\label{fig:one}
\end{figure}

To isolate the effects of curvature on the electromagnetic field from those on the internal atomic structure, we calculate the radiative correction with the transition frequency \(\Freq\) and dipole matrix elements \({d^i}\) fixed at their flat-spacetime values.
{We take \(\tau=0\) to denote preparation of the initial state.}
To second order in \(\hat H_I\), the difference between the emission probability \(P_\downarrow(\tau)\) and the absorption probability \(P_\uparrow(\tau)\) is given by~\cite{Breuer2007}
\begin{equation}
 P_\downarrow(\tau)-P_\uparrow(\tau)
 =\frac{{d^{i*}d^j}}{\hbar^2}
 \int_{-\tau}^{\tau}ds\,e^{\ii\omega s}
 \int_{|s|/2}^{\tau-|s|/2}dT\,\FieldComm_{ij}(T,s),
 \label{eq:prob-difference}
\end{equation}
where
\begin{equation}
 \FieldComm_{ij}(T,s)
 =\big\langle[\Electric_i(T+s/2),
                    \Electric_j(T-s/2)]\big\rangle
 \label{eq:comm}
\end{equation}
is the electric-field commutator.
Here \(T\) and \(s\) are the mean and difference of the two proper times at which the electric field is evaluated, and the expectation value is taken in the initial field state.
The integral in Eq.~\eqref{eq:prob-difference} requires regularization~\cite{Satz2007,Louko2008} (see App.~\hyperref[appA]{A}).
For the free electromagnetic field, the commutator \(\FieldComm_{ij}\) is independent of the field state~\cite{Dappiaggi2013}.

\textit{Radiative correction to spontaneous emission}---To determine how curvature changes the electromagnetic commutator, we consider a spacetime region \(\Region\) containing the atom's trajectory from proper time \(0\) to \(\tau\).
To exclude contributions from the spacetime geometry outside \(\Region\), we require that radiation cannot leave \(\Region\) and return to the atom within this interval (see Supplemental Material (SM)~\cite{SuppMat8}).
We also require that any two events in \(\Region\) are connected by a unique geodesic lying entirely within the region.
We take \(\Region\) to be Ricci flat, with the Ricci tensor \(R_{\mu\nu}=g^{\alpha\beta}R_{\alpha\mu\beta\nu}\) vanishing throughout the region.
Here \(R_{\alpha\mu\beta\nu}\) is the Riemann curvature tensor and \(g^{\alpha\beta}\) is the inverse metric.
Ricci-flat spacetimes can have nonzero curvature, as in the case of gravitational waves propagating in vacuum or the exterior of an isolated black hole~\cite{Maggiore2007,Poisson2011}.
Tidal compression and stretching in the atom's local rest frame are described by the tidal matrix
\begin{equation}
 \Tid_{ij}=c^2R_{i0j0},
 \label{eq:tidal-matrix}
\end{equation}
where \(R_{i0j0}\) denotes the tetrad components of the Riemann tensor, with \(0\) labeling its time axis.
Along a direction specified by a unit vector \(\boldsymbol n\), tidal compression corresponds to \({n^i\Tid_{ij}n^j}>0\) and tidal stretching to \({n^i\Tid_{ij}n^j}<0\).

The electric-field commutator {in Eq.~\eqref{eq:comm}} is determined by how electromagnetic radiation propagates between points on the atom's trajectory.
Within \(\Region\), the unique geodesic between any two distinct points on this trajectory is timelike, ruling out direct propagation along the light cone between them.
Scattering by spacetime curvature can give rise to delayed propagation inside the light cone~\cite{DeWitt1960,Poisson2011}, but its contribution to the electric-field commutator vanishes to first order in curvature under our assumptions (see App.~\hyperref[appB]{B}).
The commutator therefore vanishes for nonzero \(s\) to this order.
{Using the electromagnetic correlations derived in App.~\hyperref[appB]{B} and the SM~\cite{SuppMat8,Debski2026}, we obtain}
\begin{equation}
 \FieldComm_{ij}(T,s)
 =-\frac{\ii\hbar}{3\pi\epsilon_0c^3}
 \big[\delta_{ij}\delta'''(s)+\Tid_{ij}(T)\delta'(s)\big],
 \label{eq:commutator}
\end{equation}
where \(\epsilon_0\) is the vacuum permittivity, \(\delta_{ij}\) is the Kronecker delta, and primes denote derivatives of the Dirac delta with respect to \(s\).
{The first term in Eq.~\eqref{eq:commutator} is the flat-spacetime commutator, while the second is the curvature contribution.}
{Differentiating the probability difference in Eq.~\eqref{eq:prob-difference} with respect to \(\tau\) and removing the regularization gives (see App.~\hyperref[appA]{A})
\begin{equation}
 A(\tau)=
 \frac{{d^{i*}d^j}}{\hbar^2}
 \int_{-\tau}^{\tau}ds\,
 e^{\ii\omega s}\FieldComm_{ij}(\tau,s).
 \label{eq:A-coeff}
\end{equation}}
In flat spacetime, the spontaneous decay rate is \(\RateZero{\Freq}{\Dipole}=\Freq^3|\Dipole|^2/(3\pi\epsilon_0\hbar c^3)\)~\cite{Cohen-Tannoudji1989}.
Inserting Eq.~\eqref{eq:commutator} into Eq.~\eqref{eq:A-coeff} gives
\begin{equation}
 \Spont(\tau)=\RateZero{\Freq}{\Dipole}
 \left[1-\frac{{d^{i*}}\Tid_{ij}(\tau){d^j}}{\Freq^2|\Dipole|^2}\right].
 \label{eq:result}
\end{equation}
For a given atomic transition, the radiative correction is determined entirely by the local tidal curvature.
Eq.~\eqref{eq:result} reveals a geometric counterpart of the anisotropic Purcell effect~\cite{Purcell1946,Vos2009}.
{Here the anisotropy of the electromagnetic environment arises from local tidal curvature rather than from the material structures used in nanophotonics to control spontaneous emission and quantum interference between decay channels~\cite{Agarwal2000,Jha2015}.}

To illustrate the orientation dependence of the radiative correction, we consider a linearly polarized transition with dipole moment \(\Dipole=d\bm n\), where \(d\) is its amplitude and \(\bm n\) is a real unit vector.
The fractional correction is then \(-{n^i\Tid_{ij}n^j}/\Freq^2\).
At \(\tau\), we orient the spatial axes of the atom's tetrad along the eigenvectors of \(\Tid(\tau)\), with corresponding eigenvalues \(\epsilon_x,\epsilon_y,\epsilon_z\).
The tidal matrix is trace-free in a Ricci-flat region, so \(\epsilon_x+\epsilon_y+\epsilon_z=0\) and any nonzero tidal matrix has eigenvalues of both signs.
The radiative correction thus suppresses emission along compressive dipole axes and enhances it along stretching ones.
For example, a monochromatic plane gravitational wave propagating along \(z\), with plus-polarization strain \(h_+(\tau)=h_0\cos(\Omega_{\mathrm{GW}}\tau)\) at the atom's position, produces \(\Tid=\operatorname{diag}(\epsilon_x,-\epsilon_x,0)\).
Here \(\epsilon_x=\Omega_{\mathrm{GW}}^2h_0\cos(\Omega_{\mathrm{GW}}\tau)/2\), where \(h_0\) and \(\Omega_{\mathrm{GW}}\) are the strain amplitude and angular frequency, respectively~\cite{Maggiore2007}.
For a dipole in the \(xy\) plane at angle \(\theta\) to the \(x\) axis, the fractional correction is \(-\epsilon_x\cos(2\theta)/\Freq^2\).
At the phase with \(\epsilon_x>0\) shown in Fig.~\ref{fig:one}(b), the correction is negative along \(x\), zero at \(45^\circ\), and positive along \(y\).

Eq.~\eqref{eq:result} accounts for all photon emission directions and polarizations at a fixed transition dipole orientation.
In ensemble fluorescence measurements, however, the individual dipole orientations are often uncontrolled~\cite{Koenderink2006,Barnes2020}.
For identical emitters experiencing the same tidal curvature and with uniformly distributed dipole orientations, \({\langle n^i n^j\rangle=\delta^{ij}/3}\), so that \(\langle {n^i\Tid_{ij}n^j}\rangle=\operatorname{Tr}(\Tid)/3=0\).
The orientation-averaged radiative correction thus vanishes, consistent with the absence of a rate correction found for a scalar-field model~\cite{Paczos2026}.

{The radiative correction arises from electromagnetic field correlations along the atom's trajectory and does not require the field to resolve the spatial extent of the atom.}
{In Eq.~\eqref{eq:result}, the factor \(\Tid_{ij}/\Freq^2=R_{i0j0}(c/\Freq)^2\) shows that the fractional radiative correction scales with the square of the transition wavelength \(2\pi c/\Freq\) at fixed tidal curvature and dipole orientation, without explicit dependence on atomic size.}
Yet, curvature can also modify the potential binding the atom's constituents, thereby changing its transition frequency and dipole moment~\cite{Parker1980,Janson2025}.

\textit{Tidal deformation of the atom}---{Unlike the radiative correction, the response of the atomic transition parameters to curvature depends on the details of the binding potential.}
We denote the curvature-corrected quantities by \(\Freq+\delta\Freq\) and \(\Dipole+\delta\Dipole\), respectively.
{From now on, we suppress the explicit dependence of the curvature-induced corrections on proper time \(\tau\).
At leading adiabatic order in the atomic response, expanding Eq.~\eqref{eq:result} at the instantaneous transition parameters gives the total rate correction \(\delta\Spont=\Spont-\RateZero{\Freq}{\Dipole}\) (see App.~\hyperref[appC]{C}),}
\begin{equation}
 \frac{\delta\Spont}{\RateZero{\Freq}{\Dipole}}
 =
 \underbrace{
 3\frac{\delta\Freq}{\Freq}
 +\frac{2\Real({\delta_{ij}d^{i*}\delta d^j})}{|\Dipole|^2}
 }_{\AtomicShift/\RateZero{\Freq}{\Dipole}}
 \underbrace{
 -\frac{{d^{i*}}\Tid_{ij}{d^j}}{\Freq^2|\Dipole|^2}
 }_{\RadiativeShift/\RateZero{\Freq}{\Dipole}}.
 \label{eq:atomic}
\end{equation}
Here \(\AtomicShift\) and \(\RadiativeShift\) denote the atomic and radiative corrections, respectively [Fig.~\ref{fig:one}(a)].

The atomic correction can be as large as the radiative one.
To illustrate this, we consider two charges whose relative motion is governed by an isotropic harmonic potential~\cite{Grynberg2010,Cohen-Tannoudji1989}.
For decay from the first excited state along any of the axes \(a=x,y,z\) to the ground state, the atomic and radiative corrections cancel exactly to first order in curvature.
However, this cancellation is not generic---adding a quartic term to the binding potential can restore a nonzero correction at first order in curvature (see App.~\hyperref[appC]{C}).
{This cancellation underscores that a description of radiative decay from bound emitters must account for the effects of curvature on their internal structure and the electromagnetic field into which they emit.}

\textit{Selection rule for multilevel atoms}---Although curvature can modify individual transition rates in a multilevel atom, their corrections may cancel in the total spontaneous decay rate.
{We examine this cancellation for an excited level of angular momentum \(J\), as routinely addressed in atomic spectroscopy and laser cooling, for example in strontium and ytterbium~\cite{Katori1999,Kuwamoto1999,Puljic2025}.}
We assume an isolated excited level and a rotationally invariant atomic Hamiltonian in flat spacetime.
The level then contains \(2J+1\) degenerate magnetic substates \(\ket{J,m}\), where \(m=-J,\ldots,J\) labels the angular-momentum projection \(m\hbar\) along the \(z\) axis.
The atom can be prepared in an arbitrary quantum state within this level.
We now denote by \(\delta\Spont\) the first-order curvature correction to the spontaneous decay rate summed over all accessible lower states, including every magnetic substate.

Because of rotational symmetry, the directional dependence of the total rate correction is determined by the quantum state within the excited level.
We show in App.~\hyperref[appD]{D} that
\begin{equation}
 \delta\Spont=\frac{b_J}{\hbar^2}
 \sum_{a=x,y,z}\epsilon_a\langle\hat J_a^2\rangle.
 \label{eq:J-response}
\end{equation}
Here, \(\hat J_a\) is the angular-momentum projection operator along axis \(a\).
The coefficient \(b_J\) is independent of the atomic state preparation and accounts for both the radiative and atomic corrections.
The total rate correction vanishes if \(\langle\hat J_a^2\rangle\) is the same along all three axes, since \(\epsilon_x+\epsilon_y+\epsilon_z=0\).
{A nonzero correction thus requires anisotropy of the
angular-momentum second moments \(\langle\hat J_a^2\rangle\),
which can exist even when the mean angular momentum
vanishes~\cite{Budker2002}.}
For \(J=0\), \(\langle\hat J_a^2\rangle=0\) along all three axes, while for \(J=1/2\), \(\langle\hat J_a^2\rangle=\hbar^2/4\) independently of the atomic state.
A nonzero correction to the total decay rate at first order in curvature therefore requires \(J\ge1\).

\textit{Control through quantum coherence}---Changing only the relative phase between magnetic substates of the excited level can {change the sign of} the curvature correction to the total decay rate.
To illustrate this, we consider a \(J=1\) level decaying to a \(J'=0\) level in the plane gravitational-wave background [Fig.~\ref{fig:one}(c)].
The two analyzed preparations are
\(\ket{\psi_\pm}=(\ket{-1}\pm\ket{+1})/\sqrt{2}\),
where \(\ket{m}\equiv\ket{J=1,m}\) with the quantization axis along \(z\).
The two states have identical magnetic-substate populations but differ in their relative phase.
The transitions from \(\ket{-1}\) and \(\ket{+1}\) to the same lower state have circularly polarized dipole moments of opposite handedness.
In this example, the {relative phase} determines the transition dipole direction: the dipole amplitudes combine coherently, producing a linearly polarized dipole along \(x\) for \(\ket{\psi_-}\) and along \(y\) for \(\ket{\psi_+}\)~\cite{Varshalovich1998,Agarwal2000}.
Despite their different dipole orientations, the two preparations have the same spontaneous decay rate in flat spacetime by rotational symmetry.
In curved spacetime, however, Eq.~\eqref{eq:J-response} gives opposite corrections for the two preparations,
\begin{equation}
 \delta\Spont_x=-\delta\Spont_y=-b_1\epsilon_x,
 \label{eq:preparations}
\end{equation}
where the subscripts denote the corresponding transition dipole directions.
{More generally, for \(\ket{\psi_\phi}=(\ket{-1}+e^{\ii\phi}\ket{+1})/\sqrt{2}\), the correction is \(\delta\Spont(\psi_\phi)=b_1\epsilon_x\cos\phi\) (see App.~\hyperref[appD]{D}).}
By contrast, an incoherent equal mixture of \(\ket{-1}\) and \(\ket{+1}\) is also an equal mixture of \(\ket{\psi_-}\) and \(\ket{\psi_+}\), so their opposite curvature corrections cancel.
Thus, even at fixed magnetic-substate populations, quantum coherence can determine whether curvature enhances or suppresses spontaneous decay.
Moreover, in atoms with several accessible lower states, curvature can change the relative probabilities of decay into these states even when the correction to the total decay rate vanishes{, as shown for \(J=0\to J'=1\) decay in App.~\hyperref[appD]{D}}.
The internal state of the atom after emission can thus reveal information about curvature without observing the emitted light.

\textit{Discussion and outlook}---{By treating the effects of curvature on the electromagnetic field and on the internal structure of the emitter within a common framework, we distinguish universal features of spontaneous emission in curved spacetime from those specific to the emitter.
Our multilevel description further extends the study of curvature effects beyond energy shifts and individual transition rates by revealing the role of quantum coherence and the interplay between decay channels.
The quantum structure of the emitter thus becomes a resource for engineering light--matter interactions in curved spacetime and broadens the physical mechanisms through which it encodes spacetime curvature.}

The universality of the radiative correction allows us to consider electric-dipole transitions of different microscopic origin on equal footing.
In particular, the longer wavelengths of microwave transitions in Rydberg atoms~\cite{Raimond2001,Fischer1994} and polar molecules~\cite{Bohn2017} can lead to fractional radiative corrections orders of magnitude larger than those of optical transitions.
At fixed transition dipole moment, however, the absolute correction decreases with decreasing transition frequency.
Beyond the choice of transition, the response to curvature could be tailored {in emitters with tunable binding potentials}, exploiting the interplay between the universal radiative correction {and the tidal deformation of the emitter}.
{An open} question is whether such universal radiative corrections exist for other types of transitions, including magnetic-dipole and electric-quadrupole transitions~\cite{Crosse2009,Karaveli2011,Taminiau2012,Kosik2020}.

While we have considered changes in the populations of lower atomic states, interference between decay channels can also generate atomic coherence~\cite{Agarwal2000,Lassalle2020} and entanglement between the atom and the polarization of the emitted photon~\cite{Blinov2004}.
Studies of gravitational signatures in the emitted radiation~\cite{Paczos2026} could thus be extended to investigate how spacetime curvature affects the generation of atomic coherence and atom--photon entanglement.

Such interference effects can also arise in collective emission from several atoms.
The extremely small fractional radiative correction for an individual optical emitter exposed to an astrophysical gravitational wave at Earth motivates exploring collective enhancement.
Spacetime curvature can modify not only the electromagnetic correlations along individual atomic trajectories but also those between spatially separated emitters~\cite{Arya2026}.
Since these correlations govern superradiance and subradiance~\cite{Dicke1954,Lehmberg1970,Asenjo-Garcia2017}, preparing suitable collective quantum states may enable enhancing the response to curvature.

In our companion paper~\cite{Debski2026}, we develop a general description of electromagnetic correlations in curved spacetime, establish their relation to finite-time radiative dynamics, and determine under what conditions these dynamics are governed by local curvature alone.
Extending this framework beyond the local curvature response could provide further insight into non-Markovian dynamics in curved spacetime~\cite{DeWitt1960,Chen2025a,Waghmare2026}.
In parallel, treating the motion of the emitter as a quantum degree of freedom could reveal an interplay between internal and motional quantum coherence through quantum time dilation~\cite{Sinha2011,Zych2011}, which is already known to affect spontaneous decay~\cite{Grochowski2021,Paczos2024,Debski2024}.
The analogy with the anisotropic Purcell effect also opens a complementary research direction---reproducing curvature-induced modifications of spontaneous emission in engineered electromagnetic environments~\cite{Plebanski1960,Thompson2010,Wilson2011,Michalski2026}.

\begin{acknowledgments}
\textit{Acknowledgments}---N.A., J.P., and M.Z. acknowledge the Knut and Alice Wallenberg Foundation through a Wallenberg Academy Fellowship No. 2021.0119.
K.D. acknowledges support from the European Union and the Ministry of Education, Youth and Sports of the Czech Republic through QUEENTEC (CZ.02.01.01/00/22\_008/0004649).
K.D. and R.F. are supported by the Ministry of Education, Youth and Sports of the Czech Republic through project LUC25006 under the INTER-EXCELLENCE II programme.
K.D. was supported by a Short-Term Scientific Mission grant from COST Action CA23130, ``BridgeQG: Bridging high and low energies in search of quantum gravity'', supported by COST (European Cooperation in Science and Technology).
The grant funded K.D.'s visit to Stockholm University.
P.T.G. was supported by the project CZ.02.01.01/00/22\_010/0013054 (C-MONS) within Programme JAC MSCA Fellowships at Palacký University Olomouc IV.
The Center for Quantum-Enabled Computing project is carried out within the International Research Agendas programme of the Foundation for Polish Science co-financed by the European Union under the European Funds for Smart Economy 2021-2027 (FENG).
This work is supported in part by a grant of access to OpenAI models through the ChatGPT for Academic Researchers program.
The authors made limited use of OpenAI ChatGPT-6.2 Sol to assist with manuscript revision and selected analytical checks.
Its use was directed by the authors, and all outputs were independently verified.
\end{acknowledgments}

\par
\label{end:letter}

\bibliography{TidalCorrection}
\clearpage
\onecolumngrid
\begin{center}\textbf{\large End Matter}\end{center}
\twocolumngrid
\par
\begingroup
\renewcommand{\theequation}{A\arabic{equation}}
\renewcommand{\theHequation}{A.\arabic{equation}}
\setcounter{equation}{0}
\phantomsection\label{appA}

\textit{Appendix A: Transition rates and the field commutator}---We derive the expression for Einstein's \(A\) coefficient in Eq.~\eqref{eq:A-coeff} from the transition probabilities.
Let \(P_\downarrow(\tau)\) be the probability of finding the atom in \(\ket g\) at proper time \(\tau\) after preparing it in \(\ket e\) at \(\tau=0\), and \(P_\uparrow(\tau)\) the probability for the reverse transition.
In both cases, the field starts in the same state.
Second-order perturbation theory in the dipole coupling gives~\cite{Cohen-Tannoudji1989,Breuer2007}
\begin{equation}
 P_{\downarrow,\uparrow}(\tau)
 =\frac{{d^{i*}d^j}}{\hbar^2}
 \int_0^\tau du\int_0^\tau dv\,
 e^{\ii\omega(u-v)}G^{\downarrow,\uparrow}_{ij}(u,v),
 \label{eq:A-prob}
\end{equation}
where
\(G^\downarrow_{ij}(u,v)=
\langle\hat E_i(u)\hat E_j(v)\rangle\)
and
\(G^\uparrow_{ij}(u,v)=
\langle\hat E_j(v)\hat E_i(u)\rangle\).
Subtracting the two probabilities and changing variables to \(T=(u+v)/2\) and \(s=u-v\) gives Eq.~\eqref{eq:prob-difference}.
The electric-field correlations evaluated along the atom's trajectory are singular at coincident times \(u=v\), and the probability expressions require a common regularization~\cite{Satz2007,Louko2008,Debski2026}.
Differentiating the regularized probabilities with respect to \(\tau\) gives the difference between the instantaneous transition rates,
\begin{equation}
 \begin{aligned}
 \frac{d}{d\tau}
 [P_\downarrow(\tau)-P_\uparrow(\tau)]
 ={}&\frac{2}{\hbar^2}\Real\int_0^\tau ds\,
 {d^{i*}d^j} e^{\ii\Freq s}\\
 &\times\FieldComm_{ij}(\tau-s/2,s).
 \end{aligned}
 \label{eq:A-rates}
\end{equation}
Under the assumptions of App.~\hyperref[appB]{B}, the unregularized commutator vanishes for nonzero \(s\) to first order in curvature.
Removing the common regularization from Eq.~\eqref{eq:A-rates} yields Eq.~\eqref{eq:A-coeff}, as shown in the SM~\cite{SuppMat8}.

\renewcommand{\theequation}{B\arabic{equation}}
\renewcommand{\theHequation}{B.\arabic{equation}}
\setcounter{equation}{0}
\phantomsection\label{appB}

\textit{Appendix B: Electromagnetic commutator in free fall}---We evaluate the commutator defined in Eq.~\eqref{eq:comm} within the region \(\Region\) introduced in the main text.
We treat the metric in \(\Region\) as a smooth perturbation of the Minkowski metric and expand to first order at fixed elapsed proper time \(\tau\).
To identify which contributions determine the commutator, we consider the two-point correlation function of the vector potential, \(\PotCorr_{\mu\nu'}(x,x')=\langle\Potential_\mu(x)\Potential_{\nu'}(x')\rangle\), where \(x\) and \(x'\) are two spacetime points and primed indices refer to \(x'\).
In covariant Feynman gauge and for a Hadamard state, whose short-distance field correlations have the standard vacuum singularity structure, this correlation has the form~\cite{Frob2018,Debski2026}
\begin{equation}
 \PotCorr_{\mu\nu'}=\frac{\hbar}{8\pi^2\epsilon_0c}
 \biggl[\frac{U_{\mu\nu'}}{\sigma_+}
 +V_{\mu\nu'}\log(\RegMu^2\sigma_+)+H_{\mu\nu'}\biggr].
 \label{eq:B-potential}
\end{equation}
Here \(\sigma_+\) denotes half the signed squared geodesic interval, with a prescription specifying the ordering of the field operators, and \(\RegMu\) is an arbitrary inverse-length scale.
The direct term \(U_{\mu\nu'}/\sigma_+\) describes propagation on the light cone, with
\(U_{\mu\nu'}=\Delta^{1/2}g_{\mu\nu'}\), where the van Vleck determinant \(\Delta\) describes the focusing of neighboring geodesics and the parallel propagator \(g_{\mu\nu'}\) transports vectors between the two points.
The logarithmic term with coefficient \(V_{\mu\nu'}\) can describe delayed propagation inside the light cone, known as a propagation tail.
The term \(H_{\mu\nu'}\) is smooth and can depend on the radiation state as well as the geometry~\cite{Frob2018,Debski2026}.

To evaluate the electric-field correlation \(\FieldCorr_{ij}(x,x')=\langle\Electric_i(x)\Electric_j(x')\rangle\), we express the electric-field operator as \(\Electric_i=c\,e_i^\mu e_0^\alpha\FieldStrength_{\mu\alpha}\), where \(e_0^\mu\) and \(e_i^\mu\) are the temporal and spatial tetrad vectors and \(\FieldStrength_{\mu\alpha}=\nabla_\mu\Potential_\alpha -\nabla_\alpha\Potential_\mu\).
Then,
\begin{equation}
 \FieldCorr_{ij}(x,x')=
 4c^2e_i^\mu e_0^\alpha
 e_j^{\nu'}e_0^{\beta'}
 \nabla_{[\mu}\nabla_{[\nu'}\PotCorr_{\alpha]\beta']}(x,x').
 \label{eq:B-curl}
\end{equation}
Here square brackets on indices denote antisymmetrization.
We evaluate Eq.~\eqref{eq:B-curl} for two events on the atom's trajectory at proper times \(T+s/2\) and \(T-s/2\), using the parallel-transported tetrad and taking the derivatives before restricting \(x\) and \(x'\) to the trajectory.
Evaluating the derivatives of the direct term \(U_{\mu\nu'}/\sigma_+\) in Eq.~\eqref{eq:B-potential} requires the expansions of \(\sigma\), \(\Delta\), and \(g_{\mu\nu'}\).
Since the van Vleck determinant has no first-order curvature correction in the Ricci-flat region~\cite{Poisson2011,Debski2026}, only the expansions of \(\sigma\) and \(g_{\mu\nu'}\) are needed at this order.
Using these expansions given in the SM~\cite{SuppMat8}, we obtain
\begin{equation}
 G^{+,{\rm loc}}_{ij}(T,s)=
 \frac{\hbar}{\pi^2\epsilon_0c^3}
 \left[
 \frac{\delta_{ij}}{(s-\ii0)^4}
 +\frac{\Tid_{ij}(T)}{6(s-\ii0)^2}
 \right].
 \label{eq:B-electric}
\end{equation}
The fourth-order pole gives the flat-spacetime contribution, while the second-order pole describes the effect of tidal curvature.
Including the logarithmic and smooth terms in Eq.~\eqref{eq:B-potential}, one finds that the remainder \(\mathcal R_{ij}(T,s)\equiv \FieldCorr_{ij}(T,s)-G^{+,{\rm loc}}_{ij}(T,s)\) is bounded near \(s=0\) through first order in curvature~\cite{SuppMat8,Debski2026}.

Although bounded near \(s=0\), \(\mathcal R_{ij}(T,s)\) could still contribute to the electric-field commutator \(\FieldComm_{ij}(T,s)=\FieldCorr_{ij}(T,s)-\FieldCorr_{ji}(T,-s)\) for \(s\ne0\).
Since distinct events along the atom's trajectory are timelike separated, the commutator for \(s\ne0\) is determined solely by the propagation tail associated with \(V_{\mu\nu'}\) in Eq.~\eqref{eq:B-potential}
~\cite{Frob2018}.
In the Ricci-flat region, this coefficient vanishes to first order in curvature~\cite{Mankin2001,Debski2026}, giving \(\FieldComm_{ij}(T,s)=0\) for \(s\ne0\) at this order.
The bounded remainder \(\mathcal R_{ij}(T,s)\) therefore does not contribute to the commutator, recovering Eq.~\eqref{eq:commutator}.

\renewcommand{\theequation}{C\arabic{equation}}
\renewcommand{\theHequation}{C.\arabic{equation}}
\setcounter{equation}{0}
\phantomsection\label{appC}

\textit{Appendix C: Atomic frequency and dipole corrections}---The atomic contribution in Eq.~\eqref{eq:atomic} arises from spacetime curvature acting directly on the atom's internal structure.
{At proper time \(\tau\), we write the internal Hamiltonian as \(\HamAt+\delta\HamAt(\tau)\), where \(\HamAt\) is its flat-spacetime form.}
For a nonrelativistic atom consisting of a nucleus and electrons, with constituent masses \(m_\alpha\) and position operators \(\hat{\bm r}_\alpha\) measured relative to the center of mass, the leading tidal perturbation is \({\delta\HamAt(\tau)}=\frac12{\Tid_{ij}(\tau)}\sum_\alpha m_\alpha\hat r_\alpha^i\hat r_\alpha^j\)~\cite{Parker1980,Janson2025,SuppMat8}.

This perturbation accounts for the gravitational coupling to the constituent rest masses, neglecting velocity- and spin-dependent gravitational terms and curvature corrections to the binding interaction.
When treating transitions between individual atomic eigenstates, we assume that curvature varies sufficiently slowly along the atom's trajectory for the atomic states to follow the changing internal Hamiltonian adiabatically (see SM~\cite{SuppMat8}).
Let \(\ket{n_0}\) be a normalized eigenstate of \({\HamAt}\) with energy \(E_{n0}\). {We suppress the time argument of the perturbation in the following fixed-time expressions.}
For a nondegenerate level, first-order perturbation theory gives the corrections to its energy and eigenstate~\cite{Cohen-Tannoudji1989},
\[
 \delta E_n=\langle n_0|\delta\HamAt|n_0\rangle,\qquad
 \ket{\delta n}=\sum_{m\ne n}\ket{m_0}
 \frac{\langle m_0|\delta\HamAt|n_0\rangle}{E_{n0}-E_{m0}} .
\]
For a degenerate reference level, we first diagonalize \(\delta\HamAt\) within the degenerate subspace to determine the first-order energy corrections.
For the reference transition \(\ket{e_0}\to\ket{g_0}\), the frequency correction is \(\hbar\delta\Freq=\delta E_e-\delta E_g\).
{We write the curvature-corrected dipole operator as \(\hat d^i+\delta\hat d^i\), where \(\hat d^i\) is its flat-spacetime form.}
The corresponding transition dipole matrix element is \({d^i+\delta d^i}\), with \({d^i}=\langle g_0|{\hat d^i}|e_0\rangle\) and \({\delta d^i}=\langle\delta g|{\hat d^i}|e_0\rangle
 +\langle g_0|{\hat d^i}|\delta e\rangle
 +\langle g_0|{\delta\hat d^i}|e_0\rangle \).
The first two terms describe changes in the atomic states, while the last accounts for a possible change in the dipole operator itself.
The last term vanishes in our model, where the dipole operator retains its usual form \({\hat d^i}=\sum_\alpha q_\alpha\hat r_\alpha^i\), with \(q_\alpha\) the constituent charges~\cite{SuppMat8}.

As a simple model of a bound electric dipole, consider two particles with charges \(\pm q\) and reduced mass \(\mu\), interacting through the harmonic potential \(V(r)=\mu\Omega^2r^2/2\), where \(r\) is their separation and \(\Omega\) is the flat-spacetime oscillator frequency~\cite{Grynberg2010,Cohen-Tannoudji1989}.
For the transition from the first excited state along an axis \(a=x,y,z\), chosen along an eigenvector of \(\Tid\), to the ground state, we obtain \(\Freq_a^2=\Omega^2+\epsilon_a\) and \(|{d^a+\delta d^a}|^2=\hbar q^2 / (2\mu\Freq_a)\)~\cite{SuppMat8}.
Here \(\epsilon_a\) is the corresponding eigenvalue of \(\Tid\), \(\Freq_a\) is the curvature-corrected transition frequency, and \({d^a}\) is the flat-spacetime transition dipole component along that axis {(no sum over \(a\))}.
The decay rate evaluated with the corrected atomic parameters is proportional to \(\Freq_a^3|{d^a+\delta d^a}|^2\propto\Freq_a^2\).
The fractional atomic correction is therefore \(+\epsilon_a/\Omega^2\), which exactly cancels the radiative correction \(-\epsilon_a/\Omega^2\) to first order in curvature.

To examine whether this cancellation persists beyond harmonic binding, we add a weak quartic term \(\beta\hbar\Omega(r/a_{\rm osc})^4\) to the potential, where \(a_{\rm osc}=\sqrt{\hbar/(\mu\Omega)}\) and \(0<\beta\ll1\).
The reference transition frequency \(\Freq\) and dipole moment \(\Dipole\) are evaluated at the same \(\beta\) in flat spacetime.
To first order in curvature, retaining terms linear in \(\beta\), the total correction to the spontaneous decay rate for the transition along axis \(a\) is \(\delta\Spont_a/\RateZero{\Freq}{\Dipole}=-2\beta\epsilon_a/\Omega^2\)~\cite{SuppMat8}.
The quartic term thus restores a nonzero correction, suppressing decay for a transition dipole aligned with a direction of tidal compression and enhancing it along a direction of tidal stretching.

\renewcommand{\theequation}{D\arabic{equation}}
\renewcommand{\theHequation}{D.\arabic{equation}}
\setcounter{equation}{0}
\phantomsection\label{appD}
\textit{Appendix D: Angular momentum and multilevel decay}---Under the assumptions of the main text, summing over complete lower multiplets introduces no preferred spatial direction.
Since \(\Tid\) is symmetric and trace-free, only a rank-two tensor operator can contribute to the rate correction linear in curvature.
Within a fixed {\(J\geq1\)} multiplet, such an operator is unique up to a multiplicative constant~\cite{Varshalovich1998}.
For an upper-state density matrix \(\rho_J\) at proper time \(\tau\), we have~\cite{Varshalovich1998,SuppMat8}
\begin{equation}
\begin{aligned}
 \Quadrupole^{ij}
 &=\frac{\hat J^i\hat J^j+\hat J^j\hat J^i}{2\hbar^2}
 -\frac{\delta^{ij}}{3}J(J+1)\mathbb I_J,\\
 \delta\Spont(\rho_J)
 &=b_J\Tid_{ij}\operatorname{Tr}(\rho_J\Quadrupole^{ij}),
\end{aligned}
\label{eq:D-Q}
\end{equation}
where \(\mathbb I_J\) is the identity operator on the upper level and \(\Quadrupole^{ij}\) is the angular-momentum quadrupole operator, whose expectation value characterizes atomic alignment~\cite{Budker2002}.
Since \(\Tid\) is trace-free, the term proportional to \(\delta^{ij}\) in \(\Quadrupole^{ij}\) does not contribute.
Choosing the spatial axes along the eigenvectors of \(\Tid\) then gives Eq.~\eqref{eq:J-response}.
Even for \(J\geq1\), the correction vanishes if \(\Tid_{ij}\langle{\Quadrupole^{ij}}\rangle=0\) or \(b_J=0\).

For the \(J=1\to J'=0\) example, the upper states with transition dipole moments along \(x,y,z\) are \(\ket{e_x}=\ket{\psi_-}\), \(\ket{e_y}=\ii\ket{\psi_+}\), and \(\ket{e_z}=\ket{m=0}\), respectively~\cite{Varshalovich1998}.
In flat spacetime, their transition dipole moments satisfy \({(\boldsymbol d_a)^i}=\langle g|{\hat d^i}|e_a\rangle={d\,\delta^i{}_a}\), with common amplitude \(d\) and transition frequency \(\Freq\).
In this basis, \(\langle e_a|\hat J^i|e_b\rangle=-\ii\hbar\varepsilon^i{}_{ab}\), where \(\varepsilon^i{}_{ab}\) is the Levi-Civita symbol.
The angular-momentum second moments are therefore \(\langle e_a|\hat J_b^2|e_a\rangle=\hbar^2(1-\delta_{ab})\), giving \(\delta\Spont_a=-b_1\epsilon_a\) through Eq.~\eqref{eq:J-response}.
Comparing with Eq.~\eqref{eq:atomic} yields \(b_1=\RateZero{\Freq}{\boldsymbol d_a}/\Freq^2 -\delta\Spont_{\mathrm a,a}/\epsilon_a\) for \(\epsilon_a\neq0\), where \(\delta\Spont_{\mathrm a,a}\) is the atomic contribution for the transition along axis \(a\), calculated as in App.~\hyperref[appC]{C}.
For the plane gravitational wave considered in the main text, with \(\Tid=\operatorname{diag}(\epsilon_x,-\epsilon_x,0)\), the correction for an arbitrary upper-state preparation is \(\delta\Spont(\rho_1)=2b_1\epsilon_x\Real\langle-1|\rho_1|+1\rangle\).
Only the real part of the coherence between the \(m=\pm1\) substates contributes, so the correction vanishes for any incoherent mixture of magnetic substates in this basis.

The selection rule for the total decay rate does not generally apply to individual decay channels.
To illustrate this, consider \(J=0\to J'=1\) decay into three lower states with transition dipole moments along the eigenvectors of \(\Tid\).
By rotational symmetry, the three transitions have equal frequencies and dipole strengths in flat spacetime.
At fixed atomic parameters, their fractional radiative corrections are \(-\epsilon_a/\Freq^2\).
These corrections sum to zero, but {the relative decay rates into the individual lower states are} \(p_a=\left(1-\epsilon_a / \Freq^2\right)/3 \) to first order in curvature.
{For constant curvature during decay, these ratios give the probabilities of finding the atom in the respective lower states after emission.}
Thus, curvature can modify the populations of the lower atomic states without changing the total decay rate.

\par
\label{end:endmatter}
\onecolumngrid
\clearpage
\endgroup
\twocolumngrid

\title{Supplemental Material: Universal Effects of Tidal Curvature on Radiative Decay of Multilevel Emitters}

\makeatletter
\begingroup
\let\letter@label\label
\def\label#1{\def\SM@label{#1}\def\SM@first{FirstPage}%
  \ifx\SM@label\SM@first\letter@label{FirstPageSM}\else\letter@label{#1}\fi}
\maketitle
\endgroup
\makeatother

\makeatletter
\renewcommand{\c@secnumdepth}{0}
\makeatother

\renewcommand{\thesection}{S\Roman{section}}
\renewcommand{\thesubsection}{S\Roman{section}.\arabic{subsection}}
\renewcommand{\thesubsubsection}{S\thesubsection.\arabic{subsubsection}}

\renewcommand{\thefigure}{S\arabic{figure}}
\renewcommand{\theequation}{S\arabic{equation}}
\renewcommand{\theHequation}{S.\arabic{equation}}

\makeatletter
\renewcommand{\p@subsection}{}
\renewcommand{\p@subsubsection}{}
\renewcommand{\p@figure}{}
\makeatother

\setcounter{section}{0}
\setcounter{equation}{0}
\setcounter{figure}{0}

\section{Geometrical conventions and physical assumptions}
\label{sm:frame}
\label{sm:domain}

We use a spacetime metric \(g_{\mu\nu}\) with signature \((-+++)\), with Greek indices denoting spacetime-coordinate components.
Our connection and curvature conventions are~\cite{Poisson2011}
\begin{align}
 \Gamma^\mu{}_{\alpha\beta}
 &=\tfrac12g^{\mu\nu}
 (\partial_\alpha g_{\nu\beta}
 +\partial_\beta g_{\nu\alpha}
 -\partial_\nu g_{\alpha\beta}),
 \label{eq:S-connection}\\
 R^\mu{}_{\nu\alpha\beta}
 &=\partial_\alpha\Gamma^\mu{}_{\beta\nu}
 -\partial_\beta\Gamma^\mu{}_{\alpha\nu}
 \nonumber\\
 &\quad+\Gamma^\mu{}_{\alpha\rho}
 \Gamma^\rho{}_{\beta\nu}
 -\Gamma^\mu{}_{\beta\rho}
 \Gamma^\rho{}_{\alpha\nu}.
 \label{eq:S-curvature}
\end{align}
The Ricci tensor is \(R_{\mu\nu}=R^\alpha{}_{\mu\alpha\nu}\).

The atom's center of mass follows a freely falling trajectory \(z^\mu(\tau)\), parametrized by proper time \(\tau\), with four-velocity \(u^\mu=dz^\mu/d\tau\).
{We neglect atomic recoil, assuming \(\hbar\Freq/(Mc^2)\ll1\), where \(M\) is the total mass of the atom.}
Along this trajectory, the atom carries an orthonormal
tetrad \(e_A^\mu\) satisfying~\cite{Poisson2011}
\begin{equation}
 \begin{gathered}
 e_0^\mu=u^\mu/c,\qquad
 g_{\mu\nu}e_A^\mu e_B^\nu=\eta_{AB},\\
 \nabla_u e_A^\mu=0,
 \qquad \eta_{AB}=\operatorname{diag}(-1,1,1,1).
 \end{gathered}
 \label{eq:S-frame}
\end{equation}
Here \(A,B=0,x,y,z\) label the tetrad axes, with \(i,j=x,y,z\) referring to the spatial ones, and \(\nabla_u=u^\mu\nabla_\mu\).
Parallel transport keeps the tetrad nonrotating along the atom's trajectory.
{
The curvature tensor in this frame has components
\begin{equation}
 R_{ABCD}
 =e_A^\mu e_B^\nu e_C^\rho e_D^\sigma
 R_{\mu\nu\rho\sigma}.
\end{equation}
The tidal matrix \(\Tid_{ij}=c^2R_{i0j0}\) introduced in Eq.~\eqref{eq:tidal-matrix} is thus symmetric, since \(R_{i0j0}=R_{j0i0}\).}

The calculation of the electric-field correlation in App.~\hyperref[appB]{B} involves derivatives with respect to two independent spacetime points before restricting them to the atom's trajectory.
To describe the geometry away from the trajectory, we introduce Fermi normal coordinates \((c\tau,\bm X)\), where \(\bm X\) denotes the spatial coordinates relative to the atom~\cite{Manasse1963}.
These coordinates are constructed using spatial geodesics orthogonal to the atom's trajectory.
A spacetime point with Fermi normal coordinates \((c\tau,\bm X)\) is then given by
\begin{equation}
 x(\tau,\bm X)
 =\exp_{z(\tau)}\big[X^i e_i(\tau)\big]
 =y(1),
 \label{eq:S-fermi-map}
\end{equation}
where \(y^\mu(\lambda)\), \(\lambda\in[0,1]\), satisfies the geodesic equation
\begin{equation}
 \frac{d^2y^\mu}{d\lambda^2}
 +\Gamma^\mu{}_{\alpha\beta}(y)
 \frac{dy^\alpha}{d\lambda}
 \frac{dy^\beta}{d\lambda}=0
\end{equation}
with initial conditions
\begin{equation}
 y^\mu(0)=z^\mu(\tau),\qquad
 \left.\frac{dy^\mu}{d\lambda}\right|_{\lambda=0}
 =X^i e_i^\mu(\tau).
\end{equation}
The coordinate basis vectors coincide with the tetrad vectors at \(\bm X=0\) but are generally not orthonormal away from the trajectory.

Let \(\Potential_\mu\) be the electromagnetic potential operator and \(\FieldStrength_{\mu\nu}\) the field-strength operator.
{The field strength and its electric components in the atom's local rest frame are given by}
\begin{align}
 \FieldStrength_{\mu\nu}
 &=\nabla_\mu\Potential_\nu
 -\nabla_\nu\Potential_\mu,
 \nonumber\\
 \Electric_i(\tau)
 &=c\,e_i^\mu e_0^\nu
 \FieldStrength_{\mu\nu}(z(\tau)).
 \label{eq:S-Efield}
\end{align}

We describe weak curvature by a smooth family of metrics on the region \(\Region\) introduced in the main text,
\begin{equation}
 g_{\mu\nu}^{(\CurvOrder)}
 =\eta_{\mu\nu}+\CurvOrder h_{\mu\nu}
 +\Ord(\CurvOrder^2).
 \label{eq:S-family}
\end{equation}
Here \(\eta_{\mu\nu}\) is the Minkowski metric in the
coordinates used for the expansion, \(h_{\mu\nu}\)
describes the metric perturbation, and \(\CurvOrder\ll1\)
is a dimensionless expansion parameter.
For each value of \(\CurvOrder\), the atom follows a freely falling trajectory and carries a tetrad defined by Eq.~\eqref{eq:S-frame}.
We compare the electric-field correlations evaluated along these trajectories at the same proper times.

Although the electric-field commutator is evaluated along the atom's trajectory, it can depend on the geometry through which the electromagnetic field propagates.
To exclude contributions from the geometry outside \(\Region\), we require
\begin{equation}
 J^+(z(0))\cap J^-(z(\tau))\subset\Region,
 \label{eq:S-causal-containment}
\end{equation}
where \(J^+(x)\) and \(J^-(x)\) denote the causal future and past of an event \(x\), respectively.
The region \(\Region\) is chosen to be convex normal, so that any two events within it are connected by a unique geodesic lying entirely within it.
Throughout \(\Region\), we assume Ricci flatness to first order in curvature,
\begin{equation}
 R_{\mu\nu}^{(\CurvOrder)}
 =\Ord(\CurvOrder^2).
 \label{eq:S-vacuum}
\end{equation}
Consequently, the trace of the tidal matrix, \(\Tid^i{}_i=c^2R_{00}\), vanishes to this order.

\section{Geometrical contributions to the electric-field commutator}
\label{sm:commutator}

In this section, we provide the mathematical steps underlying the derivation of the electric-field commutator in App.~\hyperref[appB]{B}.
In particular, we explain how spacetime curvature gives rise to the second-order pole in Eq.~\eqref{eq:B-electric} and under which conditions the two poles in this equation determine the complete commutator in Eq.~\eqref{eq:commutator}.
To derive the singular correlation in Eq.~\eqref{eq:B-electric}, we substitute the vector-potential correlation in Eq.~\eqref{eq:B-potential} into Eq.~\eqref{eq:B-curl}.
We use Fermi normal coordinates, writing \(x=(cu,\bm X)\) and \(x'=(cv,\bm X')\).
Let \(y(\lambda)\), with \(\lambda\in[0,1]\), be the geodesic connecting \(x'\) and \(x\), satisfying \(y(0)=x'\) and \(y(1)=x\).
The world function is defined along this geodesic as
\begin{equation}
 \sigma(x,x')=\frac12\int_0^1d\lambda\,
 g_{\mu\nu}(y)\frac{dy^\mu}{d\lambda}
 \frac{dy^\nu}{d\lambda}.
 \label{eq:S-world-function}
\end{equation}
Parallel transport of a vector \(w\) along the same geodesic defines the parallel propagator \(P^\mu{}_{\nu'}(x,x')\) through
\begin{equation}
 w^\mu(x)=P^\mu{}_{\nu'}(x,x')w^{\nu'}(x'),
\end{equation}
where unprimed and primed indices refer to \(x\) and \(x'\), respectively.
The metric parallel propagator entering Eq.~\eqref{eq:B-potential} is
\(g_{\mu\nu'}=g_{\mu\rho}(x)P^\rho{}_{\nu'}(x,x')\).
The direct term in Eq.~\eqref{eq:B-potential} has the numerator \(U_{\mu\nu'}=\Delta^{1/2}g_{\mu\nu'}\), with the van Vleck determinant \(\Delta\) introduced in App.~\hyperref[appB]{B}.

We denote evaluation at \(\bm X=\bm X'=0\) by
\(\left.\vphantom{U}\right|_z\).
The temporal derivatives are
\(\partial_0=c^{-1}\partial_u\) and
\(\partial_{0'}=c^{-1}\partial_v\).
Since the coordinate basis on the trajectory coincides with the tetrad parallel transported along it, the components of the metric parallel propagator are
\begin{equation}
 g_{00'}|_z=-1,\qquad
 g_{ij'}|_z=\delta_{ij'},\qquad
 g_{0j'}|_z=g_{i0'}|_z=0.
\end{equation}
We introduce the midpoint proper time \(T=(u+v)/2\) and the proper-time difference \(s=u-v\).
Since the two events lie on the same timelike geodesic, the world function satisfies
\begin{equation}
 \sigma|_z=-\frac{c^2s^2}{2},\qquad
 \partial_i\sigma|_z=\partial_{j'}\sigma|_z=0.
 \label{eq:S-worldline-interval}
\end{equation}

The operator ordering \(\langle\Potential_\mu(x)\Potential_{\nu'}(x')\rangle\) in Eq.~\eqref{eq:B-potential} is accounted for by the prescription~\cite{Debski2026}
\begin{equation}
 \frac{1}{\sigma_+}
 =\lim_{\eta\to0^+}\frac{1}{\sigma_\eta},
\end{equation}
where
\begin{equation}
 \sigma_\eta(x,x')=\sigma(x,x')
 +\ii c^2\eta[\vartheta(x)-\vartheta(x')]
 +\tfrac12c^2\eta^2,
 \label{eq:S-ordered-interval}
\end{equation}
and \(\vartheta(x)\) is a smooth time function that agrees with the atom's proper time along its trajectory, \(\vartheta(z(\tau))=\tau\).
On the trajectory,
\(\sigma_\eta|_z=-c^2(s-\ii\eta)^2/2\).
To express the singular terms arising from derivatives of \(1/\sigma_+\), we introduce the distributions
\begin{equation*}
 b_n(s)=\lim_{\eta\to0^+}\frac{1}{(s-\ii\eta)^n}
       \equiv(s-\ii0)^{-n}.
\end{equation*}

To identify the poles in Eq.~\eqref{eq:B-electric}, we expand \(U_{\mu\nu'}\), \(\sigma\), and their derivatives about \(s=0\).
The first-order correction to \(\Delta^{1/2}(x,x')\) depends on the Ricci tensor along the geodesic connecting \(x\) and \(x'\)~\cite{Poisson2011,Frob2018,Debski2026}.
Under the Ricci-flatness condition in Eq.~\eqref{eq:S-vacuum}, we therefore have \(\Delta^{1/2}(x,x')=1+\Ord(\CurvOrder^2)\), also for events displaced from the atom's trajectory.
To first order in curvature, the expansions needed to evaluate Eq.~\eqref{eq:B-curl} are~\cite{Debski2026}
\begin{equation}
\begin{aligned}
 U_{00'}|_z&=-1+\Ord(s^3),\\
 \partial_i\partial_{j'}U_{00'}|_z&=\Ord(s),\\
 \partial_i\partial_{j'}\sigma|_z
 &=-\delta_{ij'}-\frac{s^2}{6}\Tid_{ij'}(T)+\Ord(s^3),\\
 \partial_i U_{0j'}|_z&=\frac{s}{2c}\Tid_{ij'}(T)+\Ord(s^2),\\
 \partial_{j'}U_{i0'}|_z&=-\frac{s}{2c}\Tid_{ij'}(T)+\Ord(s^2),\\
 U_{ij'}|_z&=\delta_{ij'}+\Ord(s^3).
\end{aligned}
 \label{eq:S-endpoint-expansions}
\end{equation}
Here \(\Tid_{ij'}(T)\) denotes the components \(\Tid_{ij}(T)\) in the tetrad at proper time \(T\), with the prime indicating the index associated with \(x'\).

Substituting the direct term of Eq.~\eqref{eq:B-potential} into Eq.~\eqref{eq:B-curl} and using the symmetry of the Christoffel symbols, we obtain
\begin{align}
 G^{+,{\rm dir}}_{ij'}(T,s)
 =\frac{\hbar c}{8\pi^2\epsilon_0}\biggl[
 &\partial_i\partial_{j'}\frac{U_{00'}}{\sigma_+}
 -\partial_i\partial_{0'}\frac{U_{0j'}}{\sigma_+}\nonumber\\
 &-\partial_0\partial_{j'}\frac{U_{i0'}}{\sigma_+}
 +\partial_0\partial_{0'}\frac{U_{ij'}}{\sigma_+}
 \biggr]_z .
 \label{eq:S-four-derivatives}
\end{align}
For \(s\ne0\), we evaluate the terms in Eq.~\eqref{eq:S-four-derivatives} using the ordinary world function \(\sigma\).
Since \(\partial_i\sigma|_z=\partial_{j'}\sigma|_z=0\) [Eq.~\eqref{eq:S-worldline-interval}], we obtain
\begin{equation}
 \left.\partial_i\partial_{j'}\frac{U_{00'}}{\sigma}\right|_z
 =\left.\left(
 \frac{\partial_i\partial_{j'}U_{00'}}{\sigma}
 -\frac{U_{00'}\partial_i\partial_{j'}\sigma}{\sigma^2}
 \right)\right|_z .
 \label{eq:S-time-time-derivative}
\end{equation}
Substituting the expansions of \(U_{00'}\), \(\partial_i\partial_{j'}U_{00'}\), and \(\partial_i\partial_{j'}\sigma\) from Eq.~\eqref{eq:S-endpoint-expansions}, we obtain
\begin{equation}
 \left.\partial_i\partial_{j'}\frac{U_{00'}}{\sigma}\right|_z
 =-\frac{4\delta_{ij'}}{c^4s^4}
 -\frac{2\Tid_{ij'}(T)}{3c^4s^2}
 +\Ord(s^{-1}).
\end{equation}
For the second and third terms in Eq.~\eqref{eq:S-four-derivatives}, we express the temporal derivatives as \(\partial_0=c^{-1}(\tfrac12\partial_T+\partial_s)\) and \(\partial_{0'}=c^{-1}(\tfrac12\partial_T-\partial_s)\).
Substituting the expansions in Eq.~\eqref{eq:S-endpoint-expansions}, we obtain
\begin{align}
 &-\left.\partial_i\partial_{0'}\frac{U_{0j'}}{\sigma}\right|_z
 -\left.\partial_0\partial_{j'}\frac{U_{i0'}}{\sigma}\right|_z\\
 &\quad=\frac{1}{c^3}(\partial_{0'}-\partial_0)
 \frac{\Tid_{ij'}(T)}{s}+\Ord(1)\\
 &\quad=\frac{2\Tid_{ij'}(T)}{c^4s^2}+\Ord(1).
\end{align}
The derivatives of \(\Tid_{ij'}(T)\) with respect to \(T\) thus cancel.
For the last term in Eq.~\eqref{eq:S-four-derivatives}, the expansion of \(U_{ij'}\) gives
\begin{align}
 \left.\partial_0\partial_{0'}\frac{U_{ij'}}{\sigma}\right|_z
 &=-\frac{2\delta_{ij'}}{c^2}
 \partial_0\partial_{0'}\frac{1}{s^2}+\Ord(1)\\
 &=\frac{12\delta_{ij'}}{c^4s^4}+\Ord(1).
\end{align}
Adding the four contributions in Eq.~\eqref{eq:S-four-derivatives}, we obtain for \(s\ne0\)
\begin{equation}
 G^{+,{\rm dir}}_{ij'}(T,s)
 =\frac{\hbar}{\pi^2\epsilon_0c^3}
 \left[
 \frac{\delta_{ij'}}{s^4}
 +\frac{\Tid_{ij'}(T)}{6s^2}
 \right]+\Ord(s^{-1}).
\end{equation}

The above calculation determines the fourth- and second-order poles in Eq.~\eqref{eq:B-electric} but leaves open the possibility of a simple pole.
To examine whether such a pole arises, we retain the full dependence on \(\Tid\) between proper times \(v\) and \(u\).
We denote the term linear in \(\CurvOrder\) in \(G^{+,{\rm dir}}_{ij'}(T,s)\) by \(\delta G^{+,{\rm dir}}_{ij'}(T,s)\).
For \(s\ne0\), this correction is given by~\cite{Debski2026}
\begin{equation}
 \delta G^{+,{\rm dir}}_{ij'}(T,s)
 =\frac{\hbar}{\pi^2\epsilon_0c^3s^2}
 \int_{-1/2}^{1/2}d\xi\,
 \left(\frac18+\frac{\xi^2}{2}\right)
 \Tid_{ij'}(T+\xi s).
 \label{eq:S-linear-direct}
\end{equation}
Here \(T+\xi s\) parametrizes the proper times between \(v=T-s/2\) and \(u=T+s/2\).
Expanding \(\Tid_{ij'}(T+\xi s)=\Tid_{ij'}(T)+\xi s\,\partial_T\Tid_{ij'}(T)+\Ord(s^2)\), we find that the term linear in \(s\) vanishes upon integration in Eq.~\eqref{eq:S-linear-direct}, since \(\xi(1/8+\xi^2/2)\) is odd in \(\xi\).
The remaining contribution beyond the second-order pole is therefore bounded as \(s\to0\), excluding a simple pole.

Taking the derivatives in Eq.~\eqref{eq:B-curl} with the prescription in Eq.~\eqref{eq:S-ordered-interval} before taking \(\eta\to0^+\) gives the ordered poles \(b_4(s)\) and \(b_2(s)\) in Eq.~\eqref{eq:B-electric}~\cite{Frob2018,Debski2026}.
While the above calculation determines the poles arising from the direct contribution, the logarithmic term \(V_{\mu\nu'}\log(\RegMu^2\sigma_+)\) in Eq.~\eqref{eq:B-potential} could introduce further singularities.
Moreover, terms proportional to \(\delta(s)\) or its derivatives would be invisible in the calculation for \(s\ne0\).
To account for these possibilities, we consider the remainder
\begin{equation}
 \mathcal R_{ij}(T,s)
 =\FieldCorr_{ij}(T,s)-G^{+,{\rm loc}}_{ij}(T,s).
 \label{eq:S-field-remainder}
\end{equation}
Using the expansion of \(V_{\mu\nu'}\) about coincidence~\cite{Belokogne2016,Frob2018} and the prescription in Eq.~\eqref{eq:S-ordered-interval}, Ref.~\cite{Debski2026} shows that \(\mathcal R_{ij}(T,s)\) is represented by a bounded function near \(s=0\) at zeroth and first order in curvature.

According to Eq.~\eqref{eq:S-field-remainder}, the contribution of \(\mathcal R_{ij}(T,s)\) to the electric-field commutator \(\FieldComm_{ij}(T,s)=\FieldCorr_{ij}(T,s)-\FieldCorr_{ji}(T,-s)\) is \(\mathcal R_{ij}(T,s)-\mathcal R_{ji}(T,-s)\).
The boundedness of \(\mathcal R_{ij}(T,s)\) does not exclude this contribution for \(s\ne0\).
To determine this contribution, we introduce the retarded and advanced Green functions \(G^{\rm ret}_{\mu\nu'}(x,x')\) and \(G^{\rm adv}_{\mu\nu'}(x,x')\) of the vector potential in covariant Feynman gauge.
These describe the response to a source at \(x'\), with support in \(J^+(x')\) and \(J^-(x')\), respectively~\cite{Bar2007,Frob2018}.
Their difference determines the difference between the two orderings of the vector-potential correlation in Eq.~\eqref{eq:B-potential}~\cite{Frob2018},
\begin{equation}
 \PotCorr_{\mu\nu'}(x,x')
 -\PotCorr_{\nu'\mu}(x',x)
 =-\frac{\ii\hbar}{\epsilon_0 c}
 \left(G^{\rm ret}_{\mu\nu'}(x,x')
 -G^{\rm adv}_{\mu\nu'}(x,x')\right).
 \label{eq:S-potential-commutator}
\end{equation}
Under the causal-containment condition in Eq.~\eqref{eq:S-causal-containment}, we assume that the electromagnetic response at \(x\) to a source at \(x'\) can be determined uniquely by solving Maxwell's equations within \(\Region\)~\cite{Bar2007,Debski2026}.
Within \(\Region\), the retarded Green function for \(x\in J^+(x')\) takes the form~\cite{Poisson2011,Debski2026}
\begin{equation}
 G^{\rm ret}_{\mu\nu'}(x,x')
 =\frac{1}{4\pi}
 \left[U_{\mu\nu'}\delta(\sigma)
 -V_{\mu\nu'}\Theta(-\sigma)\right],
 \label{eq:S-green-direct-tail}
\end{equation}
where \(\Theta\) is the Heaviside step function.
The coefficient \(V_{\mu\nu'}\) in Eq.~\eqref{eq:S-green-direct-tail} is the same geometric coefficient that multiplies \(\log(\RegMu^2\sigma_+)\) in Eq.~\eqref{eq:B-potential}~\cite{Frob2018,Debski2026}.
To evaluate the derivatives in Eq.~\eqref{eq:B-curl}, we need to determine \(V_{\mu\nu'}(x,x')\) also away from the atom's trajectory.
For \(u>v\), we therefore require
\begin{equation}
 J^+(x')\cap J^-(x)\subset\Region
\end{equation}
for all \(x\) and \(x'\) in sufficiently small neighborhoods of \(z(u)\) and \(z(v)\), respectively.
With this extension of the causal-containment condition in Eq.~\eqref{eq:S-causal-containment}, Ricci flatness throughout \(\Region\) [Eq.~\eqref{eq:S-vacuum}] gives~\cite{Mankin2001,Debski2026}
\begin{equation}
 V_{\mu\nu'}(x,x')=\Ord(\CurvOrder^2)
\end{equation}
for all such pairs of events.
Since \(V_{\mu\nu'}(x,x')\) vanishes to first order in curvature also away from the atom's trajectory, its derivatives give no contribution to the electric-field commutator for \(s\ne0\) at this order.
The direct contribution to \(G^{\rm ret}_{\mu\nu'}-G^{\rm adv}_{\mu\nu'}\) is proportional to \(\delta(\sigma)\)~\cite{Poisson2011}.
Along the trajectory, \(\sigma|_z=-c^2s^2/2\) [Eq.~\eqref{eq:S-worldline-interval}], so this contribution also vanishes for \(s\ne0\).
Thus, to first order in curvature, both the electric-field commutator and the difference between the two orderings of the singular correlation in Eq.~\eqref{eq:B-electric} vanish for \(s\ne0\).
According to Eq.~\eqref{eq:S-field-remainder}, we then have
\begin{equation*}
 \mathcal R_{ij}(T,s)-\mathcal R_{ji}(T,-s)=0,
 \qquad s\ne0.
\end{equation*}
Since both remainders are represented by bounded functions near \(s=0\), their difference vanishes also as a distribution at this order.
Subtracting the two orderings of the singular correlation in Eq.~\eqref{eq:B-electric} and using \(b_4(s)-b_4(-s)=-\ii\pi\delta'''(s)/3\) and \(b_2(s)-b_2(-s)=-2\ii\pi\delta'(s)\), we recover Eq.~\eqref{eq:commutator}.
In Sec.~\ref{sm:orders}, we regularize the zeroth- and first-order terms of this commutator separately.

\section{Derivation of the radiative decay rate}
\label{sm:orders}

{In this section, we derive Eq.~\eqref{eq:A-coeff} from the transition-rate difference in Eq.~\eqref{eq:A-rates} for fixed transition frequency \(\Freq\) and transition dipole moment \(\Dipole\).
The Dirac delta derivatives in Eq.~\eqref{eq:commutator} occur at the lower integration limit \(s=0\) in Eq.~\eqref{eq:A-rates}, so the latter expression requires regularization.}

Following Ref.~\cite{Debski2026}, we regularize both transition probabilities in Eq.~\eqref{eq:A-prob} by replacing the electric-field operators with
\begin{equation}
 \Electric_{i,c}(t)
 =\int_{-\tau_c}^{\tau_c}da\,
 k_{\tau_c}(a)\Electric_i(t+a),
 \label{eq:S-field-smoothing}
\end{equation}
where \(k_{\tau_c}(a)=k(a/\tau_c)/\tau_c\) and \(k\) is a real, smooth, symmetric function that vanishes outside \([-1,1]\) and satisfies \(\int_{-1}^{1}dx\,k(x)=1\).
Since the averaging in Eq.~\eqref{eq:S-field-smoothing} involves field operators at proper times in \([-\tau_c,\tau+\tau_c]\) rather than \([0,\tau]\), we extend the causal-containment condition in Eq.~\eqref{eq:S-causal-containment} to
\begin{equation}
 J^+(z(-\tau_c))\cap J^-(z(\tau+\tau_c))\subset\Region.
 \label{eq:S-enlarged-diamond}
\end{equation}
Applying Eq.~\eqref{eq:S-field-smoothing} to the electric-field operators at proper times \(u\) and \(v\) shifts these times by \(a\) and \(b\), respectively.
In terms of \(T=(u+v)/2\) and \(s=u-v\), the regularized commutator is therefore
\begin{equation}
 \begin{aligned}
 \FieldComm_{ij,c}(T,s)
 ={}&\int_{-\tau_c}^{\tau_c}da
 \int_{-\tau_c}^{\tau_c}db\,
 k_{\tau_c}(a)k_{\tau_c}(b)\\
 &\times\FieldComm_{ij}
 \left(T+\frac{a+b}{2},s+a-b\right).
 \end{aligned}
 \label{eq:S-commutator-smoothing}
\end{equation}
We denote by \(P_{\downarrow,c}\) and \(P_{\uparrow,c}\) the transition probabilities in Eq.~\eqref{eq:A-prob} calculated with the regularized electric-field operators.
Using Eq.~\eqref{eq:A-rates} with the commutator in Eq.~\eqref{eq:S-commutator-smoothing}, we obtain
\begin{equation}
 \begin{aligned}
 A_c(\tau)
 &\equiv\frac{d}{d\tau}
 [P_{\downarrow,c}(\tau)-P_{\uparrow,c}(\tau)]\\
 &=\frac{2}{\hbar^2}\Real\int_0^\tau ds\,
 {d^{i*}d^j} e^{\ii\Freq s}
 \FieldComm_{ij,c}(\tau-s/2,s).
 \end{aligned}
 \label{eq:S-regularized-rate}
\end{equation}
To remove the regularization, we evaluate the limit
\begin{equation}
 A(\tau)=\lim_{\tau_c\to0}A_c(\tau)
 \label{eq:S-rate-limit}
\end{equation}
at fixed \(\tau>0\) and \(\Freq\), separately for the zeroth- and first-order contributions in curvature.

To understand how the time dependence of \(\Tid\) enters the limit in Eq.~\eqref{eq:S-rate-limit}, we substitute Eq.~\eqref{eq:S-commutator-smoothing} into Eq.~\eqref{eq:S-regularized-rate}.
The unregularized commutator is then evaluated at the midpoint proper time and proper-time difference
\begin{equation}
 T'=\tau-\frac{s}{2}+\frac{a+b}{2},
 \qquad
 s'=s+a-b.
 \label{eq:S-shifted-arguments}
\end{equation}
Since the commutator in Eq.~\eqref{eq:commutator} is supported at \(s'=0\), only \(s=b-a\) contributes to the averaging integral.
With \(|a|,|b|\leq\tau_c\), the regularized commutator therefore vanishes for \(|s|>2\tau_c\).
For the proper times contributing to Eq.~\eqref{eq:S-regularized-rate}, we thus have
\begin{equation}
 |T'-\tau|
 \leq\frac{|s|+|a|+|b|}{2}
 \leq2\tau_c.
 \label{eq:S-midpoint-support}
\end{equation}
Hence, as \(\tau_c\) decreases, the tidal matrix \(\Tid(T')\) entering the commutator is evaluated over an increasingly short proper-time interval around \(\tau\).

According to Eq.~\eqref{eq:S-midpoint-support}, \(T'\to\tau\) as \(\tau_c\to0\).
We therefore separate the contribution of \(\Tid(\tau)\) to the transition-rate difference from that arising from \(\Tid(T')-\Tid(\tau)\).
Although the latter vanishes as \(\tau_c\to0\), its contribution to the rate need not vanish because the commutator contains derivatives of the Dirac delta function.
Indeed, setting \(T=\tau-s/2\) in Eq.~\eqref{eq:commutator} and using \(s\delta'(s)=-\delta(s)\), we obtain
\begin{equation}
 \begin{aligned}
 &\FieldComm_{ij}(\tau-s/2,s)
 -\FieldComm_{ij}(\tau,s)=
 -\frac{\ii\hbar}{6\pi\epsilon_0c^3}
 \partial_\tau\Tid_{ij}(\tau)\delta(s).
 \end{aligned}
\end{equation}
Thus, the variation of the tidal matrix introduces a term proportional to its proper-time derivative in the commutator evaluated at \(T=\tau-s/2\).
We denote by \(\FieldComm_{ij,c}^{(\tau)}(s)\) the regularized commutator obtained by setting \(T=\tau\) in the commutator under the integral in Eq.~\eqref{eq:S-commutator-smoothing},
\begin{equation}
 \begin{aligned}
 \FieldComm_{ij,c}^{(\tau)}(s)
 ={}&\int_{-\tau_c}^{\tau_c}da
 \int_{-\tau_c}^{\tau_c}db\,
 k_{\tau_c}(a)k_{\tau_c}(b)\\
 &\times\FieldComm_{ij}(\tau,s+a-b).
 \end{aligned}
 \label{eq:S-frozen-commutator}
\end{equation}
The corresponding transition-rate difference is
\begin{equation}
 A_c^{(\tau)}(\tau)
 =\frac{2}{\hbar^2}\Real\int_0^\tau ds\,
 {d^{i*}d^j} e^{\ii\Freq s}
 \FieldComm_{ij,c}^{(\tau)}(s).
 \label{eq:S-frozen-rate}
\end{equation}
The contribution due to the temporal variation of the tidal matrix is then
\begin{equation}
 \Delta A_c(\tau)
 =A_c(\tau)-A_c^{(\tau)}(\tau).
 \label{eq:S-midpoint-difference}
\end{equation}
We evaluate the limits of \(A_c^{(\tau)}(\tau)\) and \(\Delta A_c(\tau)\) separately as \(\tau_c\to0\).

We first evaluate \(A_c^{(\tau)}(\tau)\).
For \(2\tau_c<\tau\), Eq.~\eqref{eq:S-frozen-rate} includes the entire positive-\(s\) support of \(\FieldComm_{ij,c}^{(\tau)}(s)\).
Since \(\FieldComm_{ij,c}^{(\tau)}(s)\) is imaginary and odd in \(s\), and symmetric in \(i,j\), Eq.~\eqref{eq:S-frozen-rate} becomes
\begin{equation*}
 A_c^{(\tau)}(\tau)
 =\frac{{d^{i*}d^j}}{\hbar^2}
 \int_{-\tau}^{\tau}ds\,e^{\ii\Freq s}
 \FieldComm_{ij,c}^{(\tau)}(s).
\end{equation*}
Substituting Eq.~\eqref{eq:S-frozen-commutator} and changing the integration variable to \(s'=s+a-b\), we obtain a factor \(e^{-\ii\Freq(a-b)}\).
Introducing the Fourier transform of the averaging kernel,
\begin{equation*}
 \widetilde{k}_{\tau_c}(\Freq)
 =\int_{-\tau_c}^{\tau_c}da\,
 e^{\ii\Freq a}k_{\tau_c}(a),
\end{equation*}
the integrals over \(a\) and \(b\) give the factor
\(\widetilde{k}_{\tau_c}(-\Freq)
\widetilde{k}_{\tau_c}(\Freq)
=|\widetilde{k}_{\tau_c}(\Freq)|^2\).
We thus obtain~\cite{Debski2026}
\begin{equation}
 \begin{aligned}
 A_c^{(\tau)}(\tau)
 ={}&|\widetilde{k}_{\tau_c}(\Freq)|^2
 \frac{{d^{i*}d^j}}{\hbar^2}\int_{-\tau}^{\tau}ds\,
 e^{\ii\Freq s}\FieldComm_{ij}(\tau,s).
 \end{aligned}
 \label{eq:S-frozen-fourier}
\end{equation}
Using \(k_{\tau_c}(a)=k(a/\tau_c)/\tau_c\) and changing the integration variable to \(x=a/\tau_c\), we obtain
\begin{equation}
 \lim_{\tau_c\to0}\widetilde{k}_{\tau_c}(\Freq)
 =\lim_{\tau_c\to0}
 \int_{-1}^{1}dx\,k(x)e^{\ii\Freq\tau_c x}
 =1,
\end{equation}
where we have used \(\int_{-1}^{1}dx\,k(x)=1\).
Eq.~\eqref{eq:S-frozen-fourier} thus gives
\begin{equation}
 \lim_{\tau_c\to0}A_c^{(\tau)}(\tau)
 =\frac{{d^{i*}d^j}}{\hbar^2}
 \int_{-\tau}^{\tau}ds\,
 e^{\ii\Freq s}\FieldComm_{ij}(\tau,s).
 \label{eq:S-frozen-limit}
\end{equation}

We now consider the contribution \(\Delta A_c(\tau)\) due to the temporal variation of the tidal matrix.
For the regularization in Eq.~\eqref{eq:S-field-smoothing}, Ref.~\cite{Debski2026} establishes the bound
\begin{equation}
 |\Delta A_c(\tau)|
 \leq C_k\frac{|\boldsymbol d|^2}{\epsilon_0\hbar c^3}
 \tau_c\Freq
 \sup_{|t-\tau|\leq2\tau_c}
 \lVert\partial_t\Tid(t)\rVert,
 \label{eq:S-midpoint-error}
\end{equation}
where \(C_k\) is a dimensionless constant depending on \(k\), and \(\lVert\cdot\rVert\) denotes the matrix operator norm.
For smooth \(\Tid(t)\), this gives
\begin{equation}
 \lim_{\tau_c\to0}\Delta A_c(\tau)=0.
 \label{eq:S-midpoint-limit}
\end{equation}
Combining Eqs.~\eqref{eq:S-frozen-limit} and~\eqref{eq:S-midpoint-limit}, we obtain
\begin{equation}
 \begin{aligned}
 A(\tau)
 &=\lim_{\tau_c\to0}
 \left[A_c^{(\tau)}(\tau)+\Delta A_c(\tau)\right]\\
 &=\frac{{d^{i*}d^j}}{\hbar^2}
 \int_{-\tau}^{\tau}ds\,
 e^{\ii\Freq s}\FieldComm_{ij}(\tau,s),
 \end{aligned}
\end{equation}
which recovers Eq.~\eqref{eq:A-coeff}.
The radiative correction in Eq.~\eqref{eq:result} therefore depends only on \(\Tid(\tau)\), and not on its proper-time derivatives, to first order in curvature.
This result does not require curvature to vary slowly compared with the transition period \(2\pi/\Freq\).

While the above limit exists for the difference of the probability derivatives, interpreting it as a difference of population decay and excitation rates requires the usual weak-coupling and short-memory conditions~\cite{Cohen-Tannoudji1998,Breuer2007,Debski2026}.

\section{Curvature-induced changes of the atomic transition parameters}
\label{sm:atomic}

In Sec.~\ref{sm:orders}, we calculated the radiative correction in Eq.~\eqref{eq:result} at fixed transition frequency \(\Freq\) and dipole moment \(\Dipole\).
For a bound emitter, curvature can also change these quantities by perturbing the internal Hamiltonian.
To calculate these changes, we derive the leading nonrelativistic tidal perturbation from the relativistic Lagrangian of the atom's constituents~\cite{Parker1980,Janson2025}.

For a constituent of mass \(m\) at displacement \(\bm r\) from the center of mass, let \(\bm v=d\bm r/d\tau\).
To quadratic order in the spatial displacement, the time-time component of the Fermi-coordinate metric is \(g^{\mathrm F}_{00}=-1-\Tid_{ij}r^ir^j/c^2\)~\cite{Manasse1963}, with \(\Tid_{ij}\) expressed in the orthonormal tetrad defined in Sec.~\ref{sm:frame}.
At leading nonrelativistic order, neglecting higher-order velocity and spatial corrections, the constituent's Lagrangian with respect to the atom's proper time is
\begin{align}
 L
 &\simeq-mc^2
 \sqrt{1+\Tid_{ij}r^ir^j/c^2-|\bm v|^2/c^2}
 \nonumber\\
 &\simeq-mc^2+\frac12m|\bm v|^2
 -\frac12m\Tid_{ij}r^ir^j .
 \label{eq:S-rest-action}
\end{align}
After subtracting the rest energy, the corresponding Hamiltonian is \(H=|\bm p|^2/(2m)+m\Tid_{ij}r^ir^j/2\), with \(\bm p=m\bm v\) at this order.

As in App.~\hyperref[appC]{C}, we write the internal Hamiltonian at proper time \(\tau\) as \(\HamAt+\delta\HamAt(\tau)\), where \(\HamAt\) is its flat-spacetime form.
Let \(m_\alpha\) and \(\bm r_\alpha\) denote the masses of the constituents and their displacements from the center of mass, respectively, with \(\sum_\alpha m_\alpha\bm r_\alpha=0\).
Summing the tidal contributions to the constituent Hamiltonians then gives
\begin{equation}
 \delta\HamAt(\tau)
 =\frac12\Tid_{ij}(\tau)
 \sum_\alpha m_\alpha\hat r_\alpha^i\hat r_\alpha^j .
 \label{eq:S-atomic-H}
\end{equation}
For two constituents, Eq.~\eqref{eq:S-atomic-H} reduces to \({\delta\HamAt(\tau)}=\mu{\Tid_{ij}(\tau)}\hat r^i\hat r^j/2\), where \(\mu\) is the reduced mass and \(\bm r\) is their relative position.
This approximation neglects velocity- and spin-dependent gravitational terms, as well as curvature-induced modifications of the binding interaction.

We treat the atomic response quasistatically, evaluating the decay rate in Eq.~\eqref{eq:result} at proper time \(\tau\) with the internal Hamiltonian \(\HamAt+\delta\HamAt(\tau)\) held fixed.
We adopt this leading adiabatic approximation for \(\Freq\Tvar\gg1\), where \(\Tvar\) is the characteristic timescale of variation of the tidal matrix \(\Tid(\tau)\).
For transitions between isolated instantaneous eigenstates \(\ket{n(\tau)}\) of the internal Hamiltonian with energies \(E_n(\tau)\), we further assume adiabatic evolution, requiring~\cite{Cohen-Tannoudji1989}
\begin{equation}
 \frac{\hbar|\langle m(\tau)|\partial_\tau\delta\HamAt(\tau)|n(\tau)\rangle|}
 {|E_n(\tau)-E_m(\tau)|^2}\ll1,
 \qquad m\ne n.
 \label{eq:S-atomic-adiabatic}
\end{equation}

At a fixed proper time, we can then use stationary perturbation theory to calculate the corrections to the atomic energies and eigenstates.
Let \(\ket{n_0}\) and \(E_{n0}\) denote the normalized eigenstates and corresponding energies of the flat-spacetime Hamiltonian, \(\HamAt\ket{n_0}=E_{n0}\ket{n_0}\).
{To first order in \(\CurvOrder\), we write \(E_n=E_{n0}+\delta E_n\) and \(\ket n=\ket{n_0}+\ket{\delta n}\).}
For a nondegenerate level, choosing \(\langle n_0|\delta n\rangle=0\), first-order perturbation theory gives~\cite{Cohen-Tannoudji1989}
\begin{align}
 \delta E_n
 &=\langle n_0|\delta\HamAt|n_0\rangle,
 \nonumber\\
 \ket{\delta n}
 &=\sum_{n'\ne n}\ket{n'_0}
 \frac{\langle n'_0|\delta\HamAt|n_0\rangle}
 {E_{n0}-E_{n'0}} .
 \label{eq:S-state-shift}
\end{align}

For an initially degenerate energy level, let \(\hat P_n=\sum_{n':E_{n'0}=E_{n0}}\ket{n'_0}\bra{n'_0}\) denote the projector onto the corresponding eigenspace of \(\HamAt\).
We then diagonalize the tidal perturbation \(\delta\HamAt\) within this eigenspace,
\begin{equation}
 {\hat P_n\delta\HamAt\hat P_n\ket{n_0}
 =\delta E_n\ket{n_0}.}
 \label{eq:S-degenerate-perturbation}
\end{equation}
If the tidal perturbation lifts the degeneracy, Eq.~\eqref{eq:S-degenerate-perturbation} determines the unperturbed basis used in the perturbative expansion.
The correction outside the degenerate eigenspace, \((\mathbb I-\hat P_n)\ket{\delta n}\), then follows from Eq.~\eqref{eq:S-state-shift} by restricting the sum to \(E_{n'0}\neq E_{n0}\).
The correction within the degenerate eigenspace, \(\hat P_n\ket{\delta n}\), however, generally requires perturbation theory to second order in \(\CurvOrder\).

The corrections to the atomic energies give the frequency shift of the transition \(\ket{e_0}\to\ket{g_0}\),
\begin{equation}
 \hbar\delta\Freq=\delta E_e-\delta E_g .
 \label{eq:S-frequency-shift}
\end{equation}
{The changes in the atomic states, in turn, contribute to the dipole correction \(\delta d^i\), where \(d^i=\langle g_0|\hat d^i|e_0\rangle\) and \(\hat d^i\) is the flat-spacetime dipole operator.
More generally, curvature can also induce a correction \(\delta\hat d^i\) to the dipole operator itself.}
For nondegenerate levels, substituting the state corrections in Eq.~\eqref{eq:S-state-shift} into the expression for \(\delta d^i\) in App.~\hyperref[appC]{C} gives
\begin{align}
 {\delta d^i}
 ={}&
 \sum_{m\ne g}
 \frac{
 \langle g_0|\delta\HamAt|m_0\rangle
 \langle m_0|{\hat d^i}|e_0\rangle
 }{E_{g0}-E_{m0}}
 \nonumber\\
 &+
 \sum_{n\ne e}
 \frac{
 \langle g_0|{\hat d^i}|n_0\rangle
 \langle n_0|\delta\HamAt|e_0\rangle
 }{E_{e0}-E_{n0}} +\langle g_0|{\delta\hat d^i}|e_0\rangle .
 \label{eq:S-dipole-shift}
\end{align}
{In our approximation, however, the dipole operator \(\hat d^i=\sum_\alpha q_\alpha\hat r_\alpha^i\), with \(q_\alpha\) the constituent charges, remains unchanged, \(\delta\hat d^i=0\).}

For degenerate levels, {the contributions from mixing outside the degenerate eigenspaces follow from Eq.~\eqref{eq:S-dipole-shift} by restricting the sums to \(E_{m0}\ne E_{g0}\) and \(E_{n0}\ne E_{e0}\), respectively.
The contribution from mixing within the degenerate eigenspaces, in turn, follows from the same expression,}
\begin{equation}
 \langle\delta g|\hat P_g\hat d^i|e_0\rangle
 +\langle g_0|\hat d^i\hat P_e|\delta e\rangle.
 \label{eq:S-degenerate-dipole}
\end{equation}
{For the oscillator transitions considered in Sec.~\ref{sm:oscillator}, however, symmetry under independent reflections of the spatial coordinates ensures that the contribution in Eq.~\eqref{eq:S-degenerate-dipole} vanishes.}

Having determined the corrections to the transition parameters, we return to Eq.~\eqref{eq:A-rates} and make the quasistatic substitutions
\begin{equation}
 \Freq\to\Freq+\delta\Freq(\tau),
 \qquad
 \Dipole\to\Dipole+\delta\Dipole(\tau).
 \label{eq:S-quasistatic-parameters}
\end{equation}
Since the corrected transition parameters are independent of the integration variable \(s\) in Eq.~\eqref{eq:A-rates}, the decay rate follows from Eq.~\eqref{eq:result} with the same substitutions.
The atomic correction is thus evaluated at leading adiabatic order, whereas the radiative correction at fixed transition parameters does not require slowly varying curvature.

The atomic correction arises from the changes in the transition parameters entering the flat-spacetime rate \(\RateZero{\Freq}{\Dipole}\),
\begin{align}
 \delta\bigl(\Freq^3|\Dipole|^2\bigr)
 ={}&3\Freq^2|\Dipole|^2\delta\Freq
+2\Freq^3\Real(\delta_{ij}d^{i*}\delta d^j).
 \label{eq:S-atomic-variation}
\end{align}
The radiative correction in Eq.~\eqref{eq:result}, in turn, is already linear in curvature and can therefore be evaluated at the unperturbed transition parameters \(\Freq\) and \(\Dipole\).
Combining both contributions gives the total rate correction in Eq.~\eqref{eq:atomic}.
Whether the atomic and radiative corrections cancel therefore depends on the binding potential, as we illustrate in Sec.~\ref{sm:oscillator}.

\section{Emitters with harmonic and weakly anharmonic binding}
\label{sm:oscillator}

The atomic correction derived in Sec.~\ref{sm:atomic} depends on the binding potential and can compensate the radiative correction.
We examine this cancellation for harmonic binding and determine how it is affected by a weak quartic perturbation.

We consider the two-particle model introduced in App.~\hyperref[appC]{C}, allowing for a general central binding potential \(V(r)\).
The internal Hamiltonian at proper time \(\tau\) is
\begin{equation}
 \HamAt+\delta\HamAt(\tau)
 =\frac{|\hat{\bm p}|^2}{2\mu}+V(\hat r)
 +\frac{\mu}{2}\Tid_{ij}(\tau)\hat r^i\hat r^j,
 \label{eq:S-relative-H}
\end{equation}
with dipole operator \(\hat d^i=q\hat r^i\).
As in App.~\hyperref[appC]{C}, we choose the spatial axes along the eigenvectors of \(\Tid\), with corresponding eigenvalues \(\epsilon_a\).

\subsection{Harmonic binding}

For the harmonic potential \(V(r)=\mu\Omega^2r^2/2\), where \(\Omega\) is the flat-spacetime oscillator frequency, the Hamiltonian in Eq.~\eqref{eq:S-relative-H} describes three independent oscillators.
The state with one excitation along axis \(a\) decays to the ground state through a dipole directed along that axis.
The curvature-corrected transition frequency \(\Freq_a\) and dipole component \(d^a+\delta d^a\) satisfy~\cite{Cohen-Tannoudji1989}
\begin{equation}
 \Freq_a^2=\Omega^2+\epsilon_a,
 \qquad
|d^a+\delta d^a|^2=\hbar q^2/(2\mu\Freq_a),
 \label{eq:S-osc-frequency}
\end{equation}
with no sum over \(a\).

Evaluating Eq.~\eqref{eq:result} at the corrected transition parameters gives
\begin{equation}
 \Spont_a\simeq
 \frac{\Freq_a|d^a+\delta d^a|^2}{3\pi\epsilon_0\hbar c^3}
 (\Freq_a^2-\epsilon_a).
 \label{eq:S-axis-rate}
\end{equation}
For harmonic binding, the product \(\Freq_a|d^a+\delta d^a|^2=\hbar q^2/(2\mu)\) is independent of curvature, while the radiative term \(-\epsilon_a\) compensates the tidal shift of \(\Freq_a^2\).
The decay rate therefore retains its flat-spacetime value \(q^2\Omega^2/(6\pi\epsilon_0\mu c^3)\) to first order in curvature.

\subsection{Weakly anharmonic binding}

To examine whether the cancellation persists beyond harmonic binding, we add a weak quartic term to the potential,
\begin{equation}
 V(r)=\frac12\mu\Omega^2r^2
 +\beta\hbar\Omega\left(\frac{r}{a_{\mathrm{osc}}}\right)^4,
 \label{eq:S-quartic-potential}
\end{equation}
where \(0<\beta\ll1\) and \(a_{\mathrm{osc}}=\sqrt{\hbar/(\mu\Omega)}\) is the oscillator length.
The quartic term preserves the symmetry under reflection of each spatial coordinate.
Since the three harmonic states with one excitation have different parities under these reflections, the quartic perturbation does not mix them.
The same symmetries ensure that the transition dipoles to the ground state remain directed along the corresponding axes, so Eq.~\eqref{eq:S-axis-rate} also applies to the anharmonic model.

To capture the leading departure from harmonic cancellation, we treat the quartic term to first order in \(\beta\) at fixed curvature.
At \(\beta=0\), the three oscillators have frequencies \(\Omega\nu_a\), where \(\nu_a=\sqrt{1+\tilde\epsilon_a}\) and \(\tilde\epsilon_a=\epsilon_a/\Omega^2\).
Let \(\ket{0}\) denote the ground state of the quadratic Hamiltonian and \(\ket{1_a}\) the state with one excitation along axis \(a\).
The difference between their quartic energy shifts gives the transition frequency,
\begin{align}
 \frac{\Freq_a}{\Omega}
 &=\nu_a+\frac{\beta}{a_{\mathrm{osc}}^4}
 \left(\langle1_a|\hat r^4|1_a\rangle
 -\langle0|\hat r^4|0\rangle\right)
 +\Ord(\beta^2)\nonumber\\
 &=\nu_a+\beta\left[
 \frac{3}{\nu_a^2}+\sum_{b\ne a}\frac{1}{\nu_a\nu_b}
 \right]+\Ord(\beta^2).
 \label{eq:S-quartic-frequency-exact}
\end{align}
The first term in brackets comes from \((\hat r^a)^4\), while the sum accounts for the cross terms \(2(\hat r^a)^2(\hat r^b)^2\) in the quartic potential.
In flat spacetime, Eq.~\eqref{eq:S-quartic-frequency-exact} gives the transition frequency \(\Freq=\Omega[1+5\beta+\Ord(\beta^2)]\).
Expanding to first order in curvature and using \(\sum_a\tilde\epsilon_a=0\), we obtain the frequency shift
\begin{equation}
 \frac{\Freq_a-\Freq}{\Omega}
 =\tilde\epsilon_a\left(\frac12-\frac{7\beta}{2}\right)
 +\Ord(\beta^2\tilde\epsilon,\tilde\epsilon^2),
 \label{eq:S-quartic-frequency}
\end{equation}
where \(\tilde\epsilon=\max_a|\tilde\epsilon_a|\).

The product \(\Freq_a|d^a+\delta d^a|^2\) entering Eq.~\eqref{eq:S-axis-rate} can be obtained directly from an oscillator-strength sum rule.
For the Hamiltonian in Eq.~\eqref{eq:S-relative-H}, the canonical commutation relations imply
\begin{equation}
 [\hat r^a,[\HamAt+\delta\HamAt,\hat r^a]]
 =\frac{\hbar^2}{\mu},
 \label{eq:S-double-commutator}
\end{equation}
with no sum over \(a\).
Taking the expectation value of Eq.~\eqref{eq:S-double-commutator} in the ground state \(\ket g\) and inserting a complete set of energy eigenstates \(\ket n\) yields~\cite{Cohen-Tannoudji1989}
\begin{equation}
 \sum_n\Freq_{ng}|\langle g|q\hat r^a|n\rangle|^2
 =\frac{\hbar q^2}{2\mu},
 \qquad
 \Freq_{ng}=\frac{E_n-E_g}{\hbar}.
 \label{eq:S-strength}
\end{equation}
For harmonic binding, only the state \(\ket{1_a}\) has a nonzero matrix element of \(q\hat r^a\) with the ground state.
At fixed curvature, the quartic perturbation can introduce additional dipole matrix elements of order \(\beta\), whose contributions to the sum rule are therefore of order \(\beta^2\).
For the transition from the perturbed state corresponding to \(\ket{1_a}\) to the ground state, we thus obtain
\begin{equation}
 \Freq_a|d^a+\delta d^a|^2
 =\frac{\hbar q^2}{2\mu}[1+\Ord(\beta^2)].
 \label{eq:S-one-line-strength}
\end{equation}

Since the order-\(\beta^2\) terms in Eq.~\eqref{eq:S-one-line-strength} vary smoothly with curvature, the curvature-induced change in the product \(\Freq_a|d^a+\delta d^a|^2\) is of relative order \(\beta^2\tilde\epsilon\).
To first order in \(\beta\), the curvature dependence of the decay rate is therefore determined entirely by \(\Freq_a^2-\epsilon_a\) in Eq.~\eqref{eq:S-axis-rate}.
Unlike for harmonic binding, however, the tidal correction of the squared transition frequency obtained from Eq.~\eqref{eq:S-quartic-frequency} is
\begin{equation}
 \Freq_a^2-\Freq^2
 =\epsilon_a(1-2\beta)
 +\Omega^2\Ord(\beta^2\tilde\epsilon,\tilde\epsilon^2).
 \label{eq:S-quartic-frequency-shift}
\end{equation}
The fractional correction to the decay rate, with \(\delta\Spont_a=\Spont_a-\RateZero{\Freq}{\Dipole}\), is then
\begin{align}
 \frac{\delta\Spont_a}{\RateZero{\Freq}{\Dipole}}
 &=\frac{\Freq_a^2-\Freq^2-\epsilon_a}{\Freq^2}
 +\Ord(\beta^2\tilde\epsilon,\tilde\epsilon^2)
 \nonumber\\
 &=-2\beta\frac{\epsilon_a}{\Omega^2}
 +\Ord(\beta^2\tilde\epsilon,\tilde\epsilon^2).
 \label{eq:S-quartic-result}
\end{align}
The quartic perturbation thus breaks the harmonic cancellation by modifying the tidal shift of the squared transition frequency, while leaving the oscillator strength of the transition unchanged to first order in \(\beta\).

\section{Angular-momentum selection rules and quantum coherence}
\label{sm:angular}
{In Sec.~\ref{sm:oscillator}, we showed that the atomic and radiative corrections to a single transition can cancel.
In multilevel atoms, however, cancellation can also occur between the curvature corrections to transitions from the same upper state to different lower states.
For rotationally symmetric binding, we derive an angular-momentum selection rule for the correction to the total decay rate.}

Transitions to orthogonal lower atomic states do not interfere, so their decay rates add.
For a transition from an upper state \(\ket e\) to a lower state \(\ket g\), let \(\Spont_{eg}\) denote the spontaneous decay rate defined in Eq.~\eqref{eq:A-coeff}.
The total spontaneous decay rate from \(\ket e\) is then
\begin{equation}
 \Spont_e=\sum_g\Spont_{eg},
 \label{eq:S-final-sum}
\end{equation}
where the sum runs over all accessible lower states.

We assume that the flat-spacetime internal Hamiltonian \(\HamAt\) is rotationally invariant and that the upper level is an isolated multiplet of angular momentum \(J\).
The sum in Eq.~\eqref{eq:S-final-sum} includes all magnetic substates of each accessible lower level and thus introduces no additional preferred direction.
Let \(\rho_J\) denote the atomic density matrix within the upper multiplet at proper time \(\tau\).
Within the quasistatic approximation of Sec.~\ref{sm:atomic}, the correction to the total decay rate is linear in \(\rho_J\) and can therefore be expressed as the expectation value of a Hermitian operator acting within the upper multiplet.
The space of such operators decomposes under rotations into one irreducible tensor representation of each rank \(k=0,\ldots,2J\)~\cite{Varshalovich1998}.
Since the tidal matrix \(\Tid\) is symmetric and trace-free, only a rank-two tensor operator can couple to \(\Tid\) to give a scalar correction to the decay rate linear in curvature.

The rank-two tensor operator can be chosen as the quadrupole operator
\begin{equation}
 \Quadrupole^{ij}
 =\frac{\hat J^i\hat J^j+\hat J^j\hat J^i}
 {2\hbar^2}
 -\frac13\delta^{ij}J(J+1)\mathbb I_J ,
 \label{eq:S-quadrupole}
\end{equation}
where \(\hat J^i\) are the angular-momentum components and \(\mathbb I_J\) is the identity operator within the upper multiplet.
The first-order correction to the total decay rate then takes the form
\begin{equation}
 \delta\Spont(\rho_J)
 =b_J\Tid_{ij}
 \operatorname{Tr}(\rho_J\Quadrupole^{ij}),
 \label{eq:S-J-response}
\end{equation}
where the coefficient \(b_J\) incorporates the radiative and atomic contributions from all decay channels and is independent of the atomic preparation within the upper multiplet.

For \(J=0\), the angular-momentum operators vanish.
For \(J=1/2\), the angular-momentum anticommutator satisfies
\begin{equation}
 \frac{\hat J^i\hat J^j+\hat J^j\hat J^i}
 {2\hbar^2}
 =\frac14\delta^{ij}\mathbb I_J ,
\end{equation}
so the quadrupole operator also vanishes.
Therefore, a nonzero first-order correction to the total decay rate requires \(J\geq1\).

For arbitrary \(J\), rotational invariance of the trace gives
\begin{equation}
 \operatorname{Tr}(\hat J^i\hat J^j)
 =\frac{\hbar^2}{3}
 (2J+1)J(J+1)\delta^{ij}.
 \label{eq:S-j-trace}
\end{equation}
Consequently, an isotropic upper-state preparation, \(\rho_J=\mathbb I_J/(2J+1)\), has \(\operatorname{Tr}(\rho_J\Quadrupole^{ij})=0\), and the first-order correction to its decay rate vanishes.
{A vanishing mean angular momentum, \(\langle\hat{\bm J}\rangle=0\), does not, however, exclude a nonzero quadrupole expectation value \(\operatorname{Tr}(\rho_J\Quadrupole^{ij})\), which characterizes atomic alignment~\cite{Budker2002}.}

When the spatial axes are chosen along the eigenvectors of \(\Tid\) with corresponding eigenvalues \(\epsilon_a\), Eq.~\eqref{eq:S-J-response} becomes
\begin{equation}
 \delta\Spont(\rho_J)
 =\frac{b_J}{\hbar^2}
 \sum_{a=x,y,z}
 \epsilon_a\operatorname{Tr}(\rho_J\hat J_a^2).
 \label{eq:S-J-eigenvalues}
\end{equation}
{Even for nonzero atomic alignment, the correction can vanish depending on the orientation of the atomic state relative to the tidal matrix.
The coefficient \(b_J\) may also vanish through cancellation between contributions from different decay channels or between the atomic and radiative contributions.}

\subsection{Coherent atomic preparations in a plane gravitational wave}
\label{sm:preparations}

Consider an upper level with \(J=1\) decaying to a lower state with \(J'=0\) in a linearly polarized gravitational wave propagating along \(z\).
At proper time \(\tau\), we choose the transverse axes along the eigenvectors of \(\Tid\), so that
\begin{equation}
 \Tid=\operatorname{diag}(\epsilon_x,-\epsilon_x,0).
 \label{eq:S-wave-tidal}
\end{equation}
Let \(\ket m\) denote the upper state with angular-momentum projection \(m\hbar\) along \(z\), and define
\begin{equation}
 \ket{\psi_\pm}
 =\frac{\ket{-1}\pm\ket{+1}}{\sqrt2}.
 \label{eq:S-coherent-states}
\end{equation}
In flat spacetime, the upper states with transition dipoles along \(x,y,z\) form a Cartesian basis, which we choose as~\cite{Varshalovich1998}
\begin{equation}
 \ket{e_x}=\ket{\psi_-},
 \qquad
 \ket{e_y}=\ii\ket{\psi_+},
 \qquad
 \ket{e_z}=\ket{m=0}.
 \label{eq:S-cartesian-states}
\end{equation}

In this basis, the angular-momentum matrix elements are \((\hat J^i)_{ab}=\langle e_a|\hat J^i|e_b\rangle =-\ii\hbar\varepsilon^i{}_{ab}\), where \(\varepsilon^i{}_{ab}\) is the Levi-Civita symbol.
Eq.~\eqref{eq:S-quadrupole} then gives
\begin{equation}
 (\Quadrupole^{ij})_{ab}
 =\frac13\delta^{ij}\delta_{ab}
 -\frac12
 (\delta^i_b\delta^j_a+\delta^j_b\delta^i_a).
 \label{eq:S-quadrupole-cartesian}
\end{equation}
Since \(\Tid\) is trace-free, its contraction with the quadrupole operator satisfies
\begin{equation}
 (\Tid_{ij}\Quadrupole^{ij})_{ab}
 =-\Tid_{ab}.
 \label{eq:S-quadrupole-contraction}
\end{equation}
For \(J=1\), the decay-rate correction in Eq.~\eqref{eq:S-J-response} is the expectation value of the operator
\begin{equation}
 \delta\hat A=b_1\Tid_{ij}\Quadrupole^{ij}.
\end{equation}
With our choice of spatial axes, this operator is diagonal in the Cartesian basis, with eigenvalues \(-b_1\epsilon_a\).

For the tidal matrix in Eq.~\eqref{eq:S-wave-tidal}, the magnetic-substate representation of \(\delta\hat A\) is
\begin{align}
 \delta\hat A
 &=-b_1\epsilon_x
 \left(
 \ket{\psi_-}\bra{\psi_-}
 -\ket{\psi_+}\bra{\psi_+}
 \right)
 \nonumber\\
 &=b_1\epsilon_x
 \left(
 \ket{-1}\bra{+1}
 +\ket{+1}\bra{-1}
 \right).
 \label{eq:S-coherence-magnetic}
\end{align}
For an arbitrary preparation \(\rho_1\) within the upper multiplet, the decay-rate correction is then
\begin{equation}
 \delta\Spont(\rho_1)
 =\operatorname{Tr}(\rho_1\delta\hat A)
 =2b_1\epsilon_x
 \Real\langle-1|\rho_1|+1\rangle .
 \label{eq:S-coherence-general}
\end{equation}

{For the superposition \(\ket{\psi_\phi}=(\ket{-1}+e^{\ii\phi}\ket{+1})/\sqrt2\), Eq.~\eqref{eq:S-coherence-general} gives
\begin{equation}
 \delta\Spont(\psi_\phi)
 =b_1\epsilon_x\cos\phi .
 \label{eq:S-phase-response}
\end{equation}}
{Thus, shifting the relative phase \(\phi\) by \(\pi\) reverses the sign of the curvature correction without changing the magnetic-substate populations.}
{For an incoherent mixture of the magnetic substates \(\ket m\), by contrast, the correction vanishes irrespective of their populations, as follows from Eq.~\eqref{eq:S-coherence-general}.}

\end{document}